\documentclass[a4paper,11pt]{article}
\ifdefined\pdfoutput\ifdefined\XeTeXversion\else\pdfoutput=1\fi\fi
\usepackage{jheppub}
\usepackage{booktabs}
\usepackage{tikz}
\usetikzlibrary{arrows.meta,calc,decorations.pathreplacing}

\newtheorem{theorem}{Theorem}
\newtheorem{proposition}{Proposition}
\newtheorem{lemma}{Lemma}

\newcommand{\Q}{\mathbb{Q}}
\newcommand{\Z}{\mathbb{Z}}
\newcommand{\F}{\mathbb{F}}
\newcommand{\abs}[1]{|#1|_p}
\newcommand{\cp}{c_p}

\title{\boldmath $p$-adic pentagon identity and state integrals on ideal triangulations}

\author[a,b]{Ilmar Gahramanov,}
\author[a]{Firdevs Karaku\c{s}}

\affiliation[a]{Department of Physics, Bo\u{g}azi\c{c}i University,\\ 34342 Bebek, Istanbul, T\"urkiye}
\affiliation[b]{Center for Mathematics and its Applications, Khazar University,\\ Mehseti St.~41, AZ1096, Baku, Azerbaijan}

\emailAdd{ilmar.gahramanov@bogazici.edu.tr}
\emailAdd{firdevs.karakus@std.bogazici.edu.tr}

\abstract{We study a state integral whose edge variables are characters of $\Q_p^\times$. The ramified pentagon identity implements the $2$-$3$ Pachner move and gives a $p$-adic Bailey lemma. A cutoff on the character conductors imposes the gluing equations to finite precision. Under a nondegeneracy condition the character sum stabilizes and equals an integral over the gluing curve. For the figure-eight knot and its sister manifold, the equal-angle partition function is $L_p(E,1)^{-1}$ at every odd prime, with $E$ the elliptic curve 15a8. For the knot $5_2$ the gluing curve has genus two, and the zeros of the differential contribute a correction to its normalized point count. In all three examples the poles in the angular holonomies lie in boundary-slope directions.}

\keywords{Topological Field Theories, Lattice Integrable Models, $p$-adic numbers, knot invariants, Bailey chain}

\begin{document}
\maketitle
\flushbottom

\section{Introduction}

In recent years, pentagon identities have appeared in many branches of mathematical physics, such as the theory of the quantum dilogarithm, quantum Teichm\"uller theory, supersymmetric gauge theories, the tetrahedron index, etc.\ (see e.g.\ \cite{Faddeev:1993rs,Kashaev:2014rea,Bozkurt:2018xno,Dimofte:2011ju,Bozkurt:2020gyy,Zenkevich:2021aus} and references therein). The first example of this kind, the pentagon identity for the quantum dilogarithm, was discovered about thirty years ago by Faddeev and Kashaev \cite{Faddeev:1993rs}. Geometrically, a pentagon identity is the 3-2 Pachner move, i.e.\ three tetrahedra glued around an edge can be replaced by two tetrahedra with the same boundary. For this reason pentagon identities provide a natural starting point for state integrals on triangulated 3-manifolds. Well-known examples are the TQFT of Andersen and Kashaev \cite{EllegaardAndersen:2011vps}, the Turaev-Viro type theory of Kashaev, Luo and Vartanov \cite{Kashaev:2012cz}, and the 3D index of Dimofte, Gaiotto and Gukov \cite{Dimofte:2011py} (see also \cite{Garoufalidis:2013axa}).

The $q$-hypergeometric analogues of the integral identities used in the present paper are well studied. The pentagon identity for the tetrahedron index and its integral form were obtained in \cite{Gahramanov:2013rda,Gahramanov:2014ona}, and the basic hypergeometric structure behind such identities was discussed in \cite{Gahramanov:2016wxi}. The corresponding star-triangle relations and solutions of the Yang-Baxter equation in terms of basic hypergeometric sums and integrals were constructed in \cite{Gahramanov:2015cva,Gahramanov:2016ilb,Gahramanov:2017idz,Gahramanov:2017ysd}, and Bailey pairs for the $q$-hypergeometric integral pentagon identity were studied in \cite{Gahramanov:2021pgu}.

Recently, Garoufalidis and Kashaev gave a general construction over an arbitrary local field $F$ \cite{Garoufalidis:2023dhd}. They associate an angled quantum dilogarithm to every local field and prove its pentagon identity. From this function they build a face-type state integral, which is invariant under $2$-$3$ moves, and two edge-type state integrals, whose state variables are elements of $F^\times$ and characters of $F^\times$, respectively. For the figure-eight knot the face-type partition function is a sum over the $F$-points of a fiber of the gluing variety, weighted by powers of the shapes and the inverse Jacobian, and it is conjectured there that such state integrals are generically expressed through point counts on the A-polynomial curve. The edge-type state integral with characters as state variables is studied there in detail for $F=\mathbb R$. In this case the tetrahedral weight is a product of three Euler gamma functions, and for the figure-eight knot the partition function is a period of an elliptic curve.

In this work, we consider the $p$-adic counterpart of the edge-type state integral with characters as state variables.\footnote{The idea to use $p$-adic numbers in mathematical physics goes back to the work of Volovich on $p$-adic strings and $p$-adic space-time \cite{Volovich:1987nq,Volovich:1987zc} (see also \cite{Freund:1987ck,Brekke:1993gf}). Soon after, Vladimirov and Volovich formulated $p$-adic quantum mechanics \cite{Vladimirov:1988bd}, and harmonic analysis on $\Q_p$ became a standard tool in this area \cite{Volovich:1988rs,Vladimirov:1994wi}. We refer the reader to the reviews \cite{Dragovich:2009hd,Dragovich:2017kge} for more details and references.} The corresponding pentagon identity is a non-archimedean analogue of the pentagon identities arising in supersymmetric gauge theories. The contribution of a chiral multiplet is replaced by the $p$-adic gamma function of a multiplicative character of $\Q_p^\times$, and the integral over the gauge fugacity by the integral over the unitary characters. In \cite{Gahramanov:2026qnx} we studied the corresponding $p$-adic star-triangle relation for power-law Boltzmann weights and constructed a factorized Yang-Baxter operator, which is unitary on $L^2(\Q_p^2)$ for imaginary spectral and spin parameters. In the same work we averaged the pair weights over the residue discs of the projective line and applied Wu's edge-interaction construction \cite{Wu:1992zzb}. The resulting $(p+1)$-state Potts model gives the Jones polynomial at $t+t^{-1}=p-1$. Here we use the pentagon identity directly as a $2$-$3$ move, without passing to a spin model on the knot diagram.

We follow the general framework of Garoufalidis and Kashaev. Our pentagon identity is the Mellin transform of their angled pentagon identity, and our tetrahedral weight is their edge-type weight for $F=\Q_p$. The Mellin transform allows us to keep track of the ramified characters and to see how the sum over them imposes the gluing equations. A cutoff at conductor exponent $K$ imposes each gluing equation $G_e=1$ only up to precision $p^{-K}$. If $h(g)$ denotes the mass of the fiber $\{G_e=g_e\}$, the partition function with the cutoff is the average of $h(g)$ over $g_e\in1+p^K\Z_p$, while the gluing curve itself has mass $h(1)$. Continuity of $h$ at $g=1$ gives convergence as $K\to\infty$, and local constancy gives equality at finite cutoff. For the figure-eight knot the standard triangulation stabilizes. After a $2$-$3$ move the limiting partition function is the same, but a correction of order $p^{-K}$ survives for $p>3$.

Let us briefly describe the results. For the state integral one needs the pentagon identity for arbitrary characters of $\Q_p^\times$, and one finds a sign which is invisible in the unramified case. We give a direct proof of this identity based on the Parseval formula on $\Q_p^\times$ (Appendix~\ref{app:pentproof}). The pentagon identity can also be written as a star-triangle relation for integral operators, which leads to a $p$-adic version of the Bailey lemma. As an application, we obtain a transformation formula for an integral of eight gamma functions, which cannot be evaluated by the pentagon identity.

The tetrahedral weight is a product of three gamma functions whose arguments multiply to $|\cdot|_p$, i.e.\ the $p$-adic analogue of the symmetric beta function, times a sign gauge. With this weight the $2$-$3$ move follows directly from the pentagon identity. By the $p$-adic beta integral, the state integral becomes an integral over the $\Q_p$-points of the gluing curve. We prove two general statements about this curve integral. First, it is invariant under the $2$-$3$ move, provided that no component of the gluing curve consists of flat tetrahedra. Second, if the gluing equations satisfy a nondegeneracy condition at the degenerate shapes, the sum over conductors stabilizes, and the character integral is equal to the curve integral.

The figure-eight knot complement is our main example. Its two-tetrahedron state integral is a single integral over characters, and the gluing equation defines the following curve
\[
uv=(1-u)^2(1-v)^2 .
\]
Already in this simplest case the character integral is not absolutely convergent, since every conductor level contributes the same amount to the absolute integral. Nevertheless, if one sums complete conductor levels, all levels of conductor exponent $f\ge3$ vanish, and the stabilized sum coincides with the curve integral. It is well known that the gluing curve is birational to the elliptic curve $E=15a8$ \cite{Sengun:2014,Fujii:2005,LMFDB15a8}. The point here is that the state integral selects the minimal invariant differential of $E$ and fixes its normalization. As a result, the partition function at equal angles is the inverse local $L$-factor $L_p(E,1)^{-1}$ at every odd prime, including $p=3,5$, where the Tamagawa numbers are equal to one. This is the $p$-adic counterpart of the period found by Garoufalidis and Kashaev for the real numbers.

Turning on the dihedral angles modifies the measure only near the four ideal points of the curve, which are the four torsion points of $E(\Q)\cong\Z/4\Z$. The contribution of each ideal point is a geometric series determined by the valuations of the peripheral functions, and we obtain a closed formula for the angle dependence. Its poles lie in the directions of the strict boundary slopes $\pm4$ of the figure-eight knot, while the fiber slope $0$ does not appear. This connects the state integral with the detection of essential surfaces by ideal points of character and deformation varieties \cite{Culler:1983,Cooper:1994vgf,HatcherThurston:1985,Tillmann:2005}. A related phenomenon was recently observed by Wong for the Kashaev-Luo-Vartanov partition function, which depends only on the peripheral angular holonomies \cite{Wong:2026}.

We also consider two other examples. For the sister manifold $m003$ the gluing curve and the measure at the complete structure are the same as for the figure-eight knot, while the angle dependence is different. For the knot $5_2$ the gluing curve has genus two, and the measure is given by a holomorphic differential with two simple zeros, which are located at two of the six ideal points. Each zero reduces the mass of its residue disc from $1/p$ to $1/[p(p+1)]$, and together the two zeros give the correction $-2/(p+1)$ to the normalized point count. The gluing equations of $5_2$ are nondegenerate, so that the sum over conductors stabilizes in this case as well. In all three examples the slopes read off from the ideal points agree with the known boundary slopes. We explain this agreement by the symplectic properties of the gluing equations found by Neumann and Zagier \cite{Neumann:1985yjj}.

The results for the three examples are summarized in Table~\ref{tab:summary}.

\begin{table}[htbp]\centering\small
\begin{tabular}{llll}\toprule
&$4_1$&$m003$&$5_2$\\\midrule
gluing curve&elliptic curve 15a8&elliptic curve 15a8&$y^2=(s^3-s^2+1)(s^3+3s^2-4s+1)$\\
genus&1&1&2\\
measure&$|\omega_E|_p$&$|\omega_E|_p$&$|s\,ds/y|_p$\\[1mm]
$Z_p^{\mathrm{curve}}$&$L_p(E,1)^{-1}$&$L_p(E,1)^{-1}$&$\dfrac{\#C^{\mathrm{ns}}(\F_p)}{p}-\dfrac{2}{p+1}$\\[3mm]
gluing equations&nondegenerate&nondegenerate&nondegenerate\\
$Z^{\mathrm{char}}_{p,K}=Z^{\mathrm{curve}}_p$&$K\ge2$&$K\ge2$&$K\ge K_0$\\
ideal points&4&4&6\\
slopes at the poles&$\pm4$&$1/2,\ -3/2$&$0,\ 4,\ 10$\\
angle dependence&\eqref{holo}&\eqref{holo}, \eqref{holom003}&\eqref{holo52}\\\bottomrule
\end{tabular}
\caption{Summary of the results at the complete structure for odd primes $p$. Here $\omega_E$ is the minimal invariant differential of the curve 15a8, and $C^{\mathrm{ns}}$ is the nonsingular part of the reduction of the genus two curve. The triangulations are the standard ones with two, two and three tetrahedra. For $5_2$ the computed cutoff integrals agree numerically with the curve integral from $K=1$ at $p=3,5$ and from $K=2$ at $p=7$.}\label{tab:summary}
\end{table}

The rest of this paper is organized as follows. In Section~\ref{sec:prelim} we fix the conventions, recall the beta integral and state the pentagon identity for ramified characters. In Section~\ref{sec:bailey} we write the pentagon identity as a star-triangle relation and construct Bailey pairs. In Section~\ref{sec:tet} we introduce the tetrahedral weight, derive the $2$-$3$ move and compare the weight with the one of Garoufalidis and Kashaev. In Section~\ref{sec:state} we define the character integral and pass to the curve representation. Section~\ref{sec:examples} is devoted to the figure-eight knot, and in Section~\ref{sec:other} we consider the sister manifold and the knot $5_2$. We conclude with a few remarks and open problems in Section~\ref{sec:concl}. The more technical parts are collected in the appendices. In Appendix~\ref{app:pentproof} we give a direct proof of the pentagon identity. In Appendix~\ref{sec:nondeg} we prove the stabilization of the conductor sum for nondegenerate gluing equations and analyze the three-tetrahedron triangulation of the figure-eight knot, and in Appendix~\ref{sec:23curve} we prove the invariance of the curve integral under the $2$-$3$ move. In Appendix~\ref{app:slopes} we relate the poles of the angle dependence to the boundary slopes and compare the results with the boundary slopes of several knots. Finally, in Appendix~\ref{app:details} we compute the conductor sum for the figure-eight knot and derive the measure for the knot $5_2$. Throughout the paper $p$ is an odd prime, and all manifolds have one cusp. The triangulations, the peripheral curves and the boundary slopes used below were obtained with the computer program SnapPy \cite{SnapPy}.

\section{The \texorpdfstring{$p$}{p}-adic beta integral and the pentagon identity}\label{sec:prelim}

In this section, we briefly recollect some basic facts on characters of $\Q_p^\times$ and on the $p$-adic gamma function, and refer the reader to \cite{Gelfand:1969,Tate:1967,Vladimirov:1994wi} for more details.

We normalize the additive Haar measure $dx$ on $\Q_p$ by $\int_{\Z_p}dx=1$ and use the additive character $\psi(x)=e^{2\pi i\{x\}_p}$. Any quasi-character of $\Q_p^\times$ can be written as
\begin{equation}
\pi(x)=\omega(x)\abs{x}^{s},
\end{equation}
where $\omega$ is a unitary character of $\Z_p^\times$, extended to $\Q_p^\times$ by the condition $\omega(p)=1$, and $s\in\mathbb C$ is defined modulo $2\pi i/\log p$. We denote the conductor exponent of $\omega$ by $f$. The number of characters of conductor exponent $f$ is $N_0=1$, $N_1=p-2$ and $N_f=(p-1)^2p^{f-2}$ for $f\ge2$. The $p$-adic gamma function is defined as follows
\begin{equation}\label{gamma}
\Gamma_p(\pi)=\int_{\Q_p}\pi(x)\abs{x}^{-1}\psi(x)\,dx
=\begin{cases}
\displaystyle\frac{1-p^{s-1}}{1-p^{-s}},& f=0,\\[3mm]
p^{fs}g(\omega),&f\ge1,
\end{cases}
\qquad
g(\omega)=p^{-f}\!\!\sum_{a\in(\Z/p^f\Z)^\times}\!\!\omega(a)\,e^{2\pi ia/p^f},
\end{equation}
where the integral is understood as the sum over the shells $\abs{x}=p^n$ and is continued meromorphically in $s$. For a character of exact conductor $f\ge1$ one has
\begin{equation}\label{gauss}
|g(\omega)|=p^{-f/2},\qquad g(\omega)\,g(\omega^{-1})=\omega(-1)\,p^{-f}.
\end{equation}
Together with $\Gamma_p(\alpha)\Gamma_p(1-\alpha)=1$ in the unramified case one obtains the reflection formula
\begin{equation}\label{reflection}
\Gamma_p(\pi)\,\Gamma_p(\abs{\cdot}\pi^{-1})=\pi(-1),
\end{equation}
valid for all quasi-characters.

We put $\cp=1-p^{-1}$ and use the multiplicative measure $d^\times x=dx/(\cp\abs{x})$ on $\Q_p^\times$, so that $\Z_p^\times$ has volume one, and the dual measure on the unitary characters,
\begin{equation}\label{measures}
\int d\mu(\pi)\,F(\pi)=\sum_\omega\int_0^{2\pi/\log p}
\frac{\log p\,dt}{2\pi}\,F\big(\omega\abs{\cdot}^{it}\big).
\end{equation}
With these normalizations the Fourier inversion formula reads
\begin{equation}\label{delta}
\int d\mu(\pi)\,\pi(z)=\delta_\times(z)=\cp\,\delta(z-1),
\end{equation}
where $\delta_\times$ is the delta distribution at $z=1$ with respect to $d^\times z$ and $\delta$ the one with respect to $dz$. The formula \eqref{delta} is understood in the sense of distributions.

\paragraph{The beta integral.}
For quasi-characters $A=\omega_A\abs{\cdot}^{a}$ and $B=\omega_B\abs{\cdot}^{b}$ with $\operatorname{Re}a,\operatorname{Re}b>0$ and $\operatorname{Re}(a+b)<1$, the $p$-adic beta integral \cite{Freund:1987ck,Brekke:1993gf} has the following form
\begin{equation}\label{beta}
B_p(A,B)=\int_{\Q_p}A(u)\,B(1-u)\,\frac{du}{\abs{u}\abs{1-u}}
=\frac{\Gamma_p(A)\Gamma_p(B)}{\Gamma_p(AB)} .
\end{equation}
Introducing the third character $C=\abs{\cdot}(AB)^{-1}$, so that $ABC=\abs{\cdot}$, and using \eqref{reflection}, we can write it in the symmetric form
\begin{equation}\label{betasign}
\Gamma_p(A)\,\Gamma_p(B)\,\Gamma_p(C)=C(-1)\,B_p(A,B),\qquad ABC=\abs{\cdot}.
\end{equation}
The sign $C(-1)$ is equal to one for unramified characters, and it fixes the signs in the gluing equations below.\footnote{We have checked \eqref{beta} numerically for ramified $A$, $B$ of conductor up to three at $p=3$ and up to two at $p=5$.}

\paragraph{The pentagon identity for ramified characters.}
The main tool of this paper is the following identity.
\begin{proposition}[pentagon identity]\label{prop:pentagon}
Let $a_i$, $b_i$, $i=1,2,3$, be quasi-characters of $\Q_p^\times$ with positive real exponents satisfying the balancing condition $\prod_{i=1}^3a_ib_i=\abs{\cdot}$. Then
\begin{equation}\label{pentagon}
\int d\mu(\pi)\,\pi(-1)\prod_{i=1}^3\Gamma_p(a_i\pi)\,\Gamma_p(b_i\pi^{-1})
=\cp\,(a_1a_2a_3)(-1)\prod_{i,j=1}^3\Gamma_p(a_ib_j).
\end{equation}
\end{proposition}
For unramified $a_i$, $b_i$ the sign $(a_1a_2a_3)(-1)$ is equal to one. The identity \eqref{pentagon} is the Mellin transform of the angled pentagon identity of Garoufalidis and Kashaev \cite{Garoufalidis:2023dhd}. We explain this relation below, and give a direct proof in Appendix~\ref{app:pentproof}. For real numbers $\dot a$, $\dot c$ and a unitary character $\alpha$ we introduce the following function
\begin{equation}\label{Psi}
\Psi_{\dot a,\dot c}(\alpha,x)=\alpha^{-1}(1-x)\,\abs{x}^{\dot c}\,\abs{1-x}^{\dot a-1},\qquad x\in\Q_p^\times .
\end{equation}
This is their angled quantum dilogarithm for $F=\Q_p$, with trivial field components of the angles. By \eqref{beta} its Mellin transform is a beta function,
\begin{equation}\label{MellinPsi}
\int_{\Q_p}\Psi_{\dot a,\dot c}(\alpha,x)\,\xi(x)\,\frac{dx}{\abs{x}}
=B_p\big(\xi\abs{\cdot}^{\dot c},\,\alpha^{-1}\abs{\cdot}^{\dot a}\big),
\end{equation}
where $\xi$ is a unitary character and $\dot a,\dot c>0$, $\dot a+\dot c<1$. In our notation their angled pentagon identity takes the form
\begin{equation}\label{GKpent}
\Psi_1(\alpha,x)\,\Psi_3(\beta,y)=\cp^{-1}\!\int d\mu(\gamma)\int_{\Q_p}\frac{dz}{\abs{z}}\;
\Psi_0\big(\alpha\gamma^{-1},\tfrac xz\big)\,\Psi_2(\gamma,z)\,\Psi_4\big(\beta\gamma^{-1},\tfrac yz\big)\,
\frac{\alpha(y/z)\,\beta(x/z)}{\gamma(xy/z^2)} ,
\end{equation}
where $\Psi_i=\Psi_{\dot a_i,\dot c_i}$ and
\begin{equation}\label{GKangles}
\dot a_1=\dot a_0+\dot a_2,\qquad \dot a_3=\dot a_2+\dot a_4,\qquad \dot c_1=\dot c_0+\dot a_4,\qquad \dot c_3=\dot a_0+\dot c_4,\qquad \dot c_2=\dot c_1+\dot c_3 .
\end{equation}
In \cite{Garoufalidis:2023dhd} it is established for an arbitrary local field and for arbitrary unitary characters $\alpha$, $\beta$, as an identity of distributions.

We multiply both sides of \eqref{GKpent} by $\xi(x)\eta(y)$, where $\xi$ and $\eta$ are unitary characters, and integrate over $x$ and $y$ with the measure $dx\,dy/\abs{xy}$. After the change of variables $x\to xz$, $y\to yz$ the right-hand side factorizes, and by \eqref{MellinPsi} one formally obtains
\begin{multline}\label{betapent}
B_p\big(\xi\abs{\cdot}^{\dot c_1},\alpha^{-1}\abs{\cdot}^{\dot a_1}\big)\,
B_p\big(\eta\abs{\cdot}^{\dot c_3},\beta^{-1}\abs{\cdot}^{\dot a_3}\big)
=\cp^{-1}\!\int d\mu(\gamma)\;
B_p\big(\beta\xi\gamma^{-1}\abs{\cdot}^{\dot c_0},\alpha^{-1}\gamma\abs{\cdot}^{\dot a_0}\big)\\
\times B_p\big(\xi\eta\abs{\cdot}^{\dot c_2},\gamma^{-1}\abs{\cdot}^{\dot a_2}\big)\,
B_p\big(\alpha\eta\gamma^{-1}\abs{\cdot}^{\dot c_4},\beta^{-1}\gamma\abs{\cdot}^{\dot a_4}\big).
\end{multline}
This is a $p$-adic analogue of the beta pentagon relation of Kashaev \cite{Kashaev:2014rea}. Writing the beta functions in terms of gamma functions by \eqref{beta} and using the reflection formula \eqref{reflection}, one finds that \eqref{betapent} coincides with \eqref{pentagon} for $\pi=\gamma$ and
\begin{equation}\label{dictionary}
\begin{aligned}
a_1&=\alpha^{-1}\abs{\cdot}^{\dot a_0},& a_2&=(\xi\eta)^{-1}\abs{\cdot}^{1-\dot a_2-\dot c_2},& a_3&=\beta^{-1}\abs{\cdot}^{\dot a_4},\\
b_1&=\beta\xi\abs{\cdot}^{\dot c_0},& b_2&=\abs{\cdot}^{\dot a_2},& b_3&=\alpha\eta\abs{\cdot}^{\dot c_4}.
\end{aligned}
\end{equation}
The balancing condition follows from \eqref{GKangles}, and the sign $(a_1a_2a_3)(-1)=(\alpha\beta\xi\eta)(-1)$ comes from the reflection formula. Since \eqref{pentagon} is invariant under $a_i\to a_i\chi$, $b_i\to b_i\chi^{-1}$, the parametrization \eqref{dictionary} covers all unitary parts of the parameters. Thus \eqref{pentagon} for ramified characters is equivalent to \eqref{betapent}.

Since \eqref{GKpent} is an identity of distributions, the above derivation is formal. In Appendix~\ref{app:pentproof} we give a direct proof of \eqref{betapent}, based on the Parseval formula on $\Q_p^\times$. As a result, \eqref{betapent} and \eqref{pentagon} hold for arbitrary characters, including the ramified ones.

\section{Bailey pairs from the pentagon identity}\label{sec:bailey}

In this section, we write the pentagon identity \eqref{pentagon} as a star-triangle relation for integral operators and use it to construct a $p$-adic version of the Bailey lemma. The Bailey lemma was originally formulated for basic hypergeometric series, and it is a powerful tool for generating new identities from known ones. Spiridonov extended it to elliptic hypergeometric series \cite{Spiridonov:2002} and introduced its integral version for elliptic hypergeometric integrals \cite{Spiridonov:2004}. Later it was observed that the integral Bailey lemma is closely related to the star-triangle relation \cite{Gahramanov:2015cva} (see also \cite{Spiridonov:2019uuw}). Bailey pairs for pentagon identities were constructed for the $q$-hypergeometric integral pentagon identity \cite{Gahramanov:2021pgu}, for the lens partition functions \cite{Gahramanov:2022jxz} and for the tetrahedron index \cite{Gahramanov:2025qrs}. In the $p$-adic case, a Bailey lemma and a transformation formula for four-point integrals were obtained in \cite{Gahramanov:2026qnx} from the star-triangle relation for power-law weights on $\Q_p$. Here we follow the star-triangle form of the construction \cite{Gahramanov:2015cva,Gahramanov:2022jxz}, but the role of the star-triangle relation is played by the pentagon identity on the characters of $\Q_p^\times$.

The aim of this section is to show that the structure known for the $q$-hypergeometric pentagon identities, i.e.\ the star-triangle relation, the Bailey lemma and the Bailey chains, also exists over $\Q_p$. In this way the pentagon identity \eqref{pentagon} leads not only to the $2$-$3$ move, but also to new integral identities, such as the transformation formula \eqref{transf} below. The state integrals of Sections~\ref{sec:tet} to~\ref{sec:other} use only the pentagon identity itself, so that this section can be skipped by the reader interested only in the state integrals. We come back to a possible relation between Bailey chains and $2$-$3$ moves in Section~\ref{sec:concl}.

\paragraph{The pentagon identity as a star-triangle relation.}
For a pair of real numbers $x=(x_1,x_2)$ and a unitary character $\chi$ let us introduce the following function
\begin{equation}\label{Vx}
V_x(\chi)=\chi(-1)\,\Gamma_p\big(\abs{\cdot}^{x_1}\chi\big)\,\Gamma_p\big(\abs{\cdot}^{x_2}\chi^{-1}\big).
\end{equation}
We will also use the notation $\langle x\rangle=x_1+x_2$ and $\bar x=(1-x_2,1-x_1)$. By the reflection formula \eqref{reflection} one has
\begin{equation}\label{Vinv}
V_x(\chi)\,V_{\bar x}(\chi)=1 .
\end{equation}
We define two operators acting on functions of a unitary character. The first one is the integral operator
\begin{equation}\label{Mop}
(M_xf)(\pi)=\frac{1}{\cp\,\Gamma_p(\abs{\cdot}^{\langle x\rangle})}\int d\mu(\rho)\,V_x(\pi\rho^{-1})\,f(\rho),
\end{equation}
and the second one is the multiplication operator
\begin{equation}\label{Dop}
(D_xf)(\pi)=V_x(\pi\rho_0^{-1})\,f(\pi),
\end{equation}
where $\rho_0$ is a fixed unitary character. Note that by \eqref{Vinv} the inverse of $D_x$ is $D_{\bar x}$. In the language of spin models, $\rho_0$ plays the role of an external spin, the operator $M_x$ describes the interaction between two spins, and the operator $D_x$ describes the interaction with the external spin.

\begin{figure}[t]\centering
\begin{tikzpicture}[line width=0.8pt,>={Stealth},
  spin/.style={circle,draw,fill=white,inner sep=1.6pt},ext/.style={circle,draw,fill=black,inner sep=1.6pt},
  int/.style={circle,draw,fill=gray!40,inner sep=1.6pt},lab/.style={font=\small,fill=white,inner sep=1pt}]
\begin{scope}
\node[spin,label=left:$\pi$] (p) at (0,0) {}; \node[spin,label=right:$\sigma$] (s) at (3,0) {};
\node[ext,label=above:$\rho_0$] (r0) at (1.5,2.4) {}; \node[int,label={[font=\small]below:$\rho$}] (r) at (1.5,0.8) {};
\draw (p)--(r) node[lab,midway]{$x$}; \draw (r)--(s) node[lab,midway]{$z$}; \draw[dashed] (r)--(r0) node[lab,midway]{$y$};
\node[font=\small] at (1.5,-0.8) {$M_x\,D_y\,M_z$};
\end{scope}
\node at (4.4,0.9) {$=$};
\begin{scope}[xshift=5.8cm]
\node[spin,label=left:$\pi$] (p) at (0,0) {}; \node[spin,label=right:$\sigma$] (s) at (3,0) {};
\node[ext,label=above:$\rho_0$] (r0) at (1.5,2.4) {};
\draw (p)--(s) node[lab,midway]{$x+z$}; \draw[dashed] (p)--(r0) node[midway,left=2pt,font=\small]{$x+y$}; \draw[dashed] (s)--(r0) node[midway,right=2pt,font=\small]{$(y_1+z_2,\,z_1+y_2)$};
\node[font=\small] at (1.5,-0.8) {$D_{x+y}\,M_{x+z}\,D_{(y_1+z_2,\,z_1+y_2)}$};
\end{scope}
\end{tikzpicture}
\caption{The star-triangle relation \eqref{STRop}. White vertices are the spins $\pi$ and $\sigma$, the black vertex is the external spin $\rho_0$, and the gray vertex $\rho$ is integrated out. Solid edges carry the kernels of the operators $M$, and dashed edges carry the multiplication operators $D$. Each edge is labeled by the pair of exponents of the corresponding function $V$.}\label{fig:str}
\end{figure}
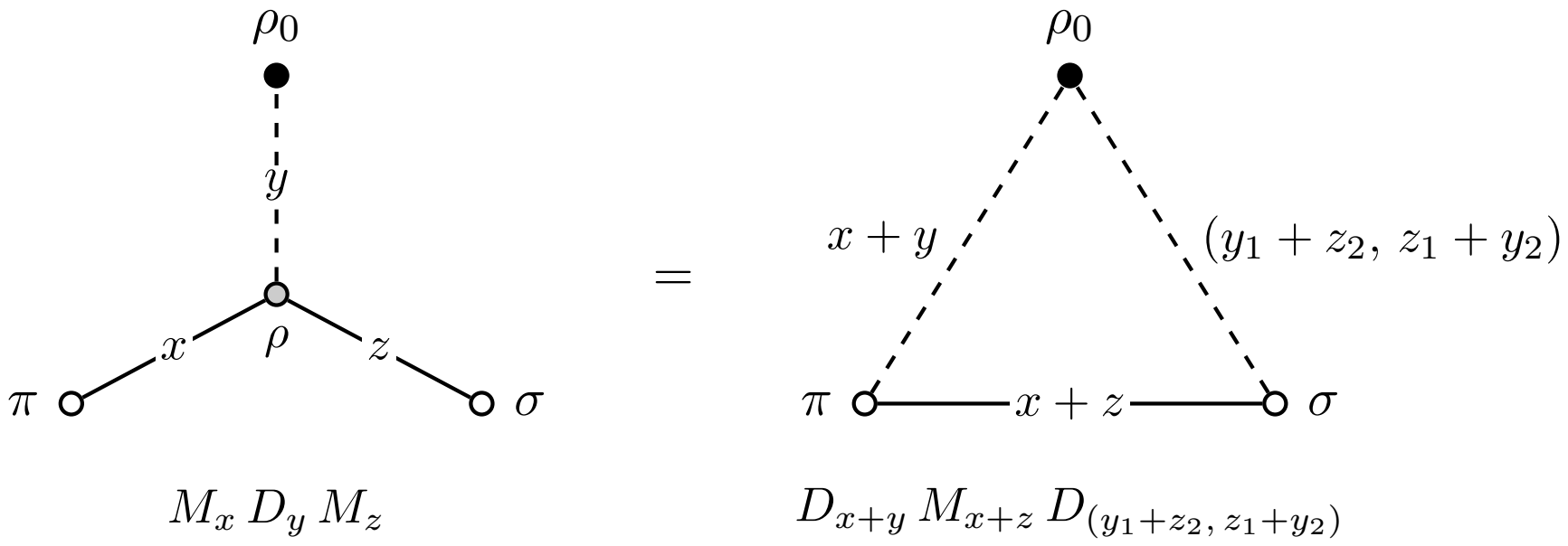

Take three pairs of positive numbers $x$, $y$, $z$ with $\langle x\rangle+\langle y\rangle+\langle z\rangle=1$. Then the pentagon identity \eqref{pentagon} can be written in the following form
\begin{equation}\label{STRop}
M_x\,D_y\,M_z=D_{x+y}\,M_{x+z}\,D_{(y_1+z_2,\,z_1+y_2)} .
\end{equation}
Indeed, the kernel of the left-hand side, as a function of $\pi$ and $\sigma$, is an integral over $\rho$ of the product $V_x(\pi\rho^{-1})V_y(\rho\rho_0^{-1})V_z(\rho\sigma^{-1})$. The six gamma functions of this product have the form of the integrand of \eqref{pentagon}, with the integration variable $\rho$ and the following parameters
\begin{equation}
a=\big(\abs{\cdot}^{x_2}\pi^{-1},\ \abs{\cdot}^{y_1}\rho_0^{-1},\ \abs{\cdot}^{z_1}\sigma^{-1}\big),\qquad
b=\big(\abs{\cdot}^{x_1}\pi,\ \abs{\cdot}^{y_2}\rho_0,\ \abs{\cdot}^{z_2}\sigma\big).
\end{equation}
The product of the three character signs is $\rho(-1)\,(\pi\rho_0\sigma)(-1)$, and the second factor cancels the sign $(a_1a_2a_3)(-1)$ in \eqref{pentagon}. Among the nine factors $\Gamma_p(a_ib_j)$ on the right-hand side of \eqref{pentagon}, the three diagonal ones do not depend on the characters, and the remaining six combine into the three functions $V$ on the right-hand side of \eqref{STRop}. Finally, the constant factors match, since $\Gamma_p(\abs{\cdot}^{\langle y\rangle})\Gamma_p(\abs{\cdot}^{\langle x\rangle+\langle z\rangle})=1$ by the reflection formula. The relation \eqref{STRop} is the $p$-adic analogue of the operator form of the star-triangle relation (see e.g.\ \cite{Gahramanov:2015cva,Chicherin:2012yn}). Its graphical form is shown in Figure~\ref{fig:str}.

\paragraph{The Bailey lemma.}
Following \cite{Gahramanov:2015cva}, we call two functions $\alpha$ and $\beta$ of a unitary character a Bailey pair with respect to $t=(t_1,t_2)$ if
\begin{equation}\label{BaileyPair}
\beta=M_t\,\alpha .
\end{equation}
\begin{lemma}[Bailey lemma]\label{lem:bailey}
Let $(\alpha,\beta)$ be a Bailey pair with respect to $t$. Let $s$ and $u$ be two pairs of positive numbers with $\langle s\rangle+\langle u\rangle=1$, and put $l=(u_1-t_2,\,u_2-t_1)$ with $u_1>t_2$, $u_2>t_1$. Then the functions
\begin{equation}\label{BaileyLemma}
\alpha'=D_u\,\alpha,\qquad \beta'=D_{\overline{s+l}}\,M_s\,D_l\,\beta
\end{equation}
form a Bailey pair with respect to $t+s$, provided the double integral defining $\beta'$ converges absolutely.
\end{lemma}
\noindent\textit{Proof.} Applying \eqref{STRop} with $x=s$, $y=l$, $z=t$, one obtains $M_sD_lM_t=D_{s+l}M_{s+t}D_u$, and therefore
\begin{equation}
\beta'=D_{\overline{s+l}}\,M_s\,D_l\,M_t\,\alpha=M_{t+s}\,D_u\,\alpha=M_{t+s}\,\alpha' .
\end{equation}
Absolute convergence permits the exchange of integrations. The function $\alpha'$ is obtained from $\alpha$ by multiplying it by two gamma functions, while the computation of $\beta'$ requires one integration.

The lemma can be applied repeatedly. We choose the parameters $(s^{(k)},u^{(k)})$ and the external characters $\rho_k$ at the $k$-th step, $k=1,\dots,n$, and put $t^{(0)}=t$ and $t^{(k)}=t^{(k-1)}+s^{(k)}$. Then one obtains the following Bailey chain
\begin{equation}\label{chain}
D_{\overline{s^{(n)}+l^{(n)}}}M_{s^{(n)}}D_{l^{(n)}}\cdots D_{\overline{s^{(1)}+l^{(1)}}}M_{s^{(1)}}D_{l^{(1)}}\,M_t
=M_{t+s^{(1)}+\ldots+s^{(n)}}\,D_{u^{(n)}}\cdots D_{u^{(1)}},
\end{equation}
where $l^{(k)}=(u^{(k)}_1-t^{(k-1)}_2,\,u^{(k)}_2-t^{(k-1)}_1)$, and the operators $D$ of the $k$-th step use the external character $\rho_k$. Applying both sides of \eqref{chain} to the delta function at a character $w$, one finds that the right-hand side becomes the kernel of $M_{t^{(n)}}$ at the point $(\pi,w)$ multiplied by $\prod_{k=1}^nV_{u^{(k)}}(w\rho_k^{-1})$, while the left-hand side is an $n$-fold integral of products of the functions $V$. Thus the Bailey chain gives a closed form of a family of multiple integrals.

\paragraph{A transformation formula for eight gamma functions.}
As one can see from \eqref{BaileyLemma}, the lemma itself does not contain more information than the pentagon identity. New identities appear for a suitable choice of the initial Bailey pair. Following \cite{Gahramanov:2015cva}, we take
\begin{equation}\label{seed}
\alpha(\rho)=\Gamma_p(A_3\rho)\,\Gamma_p(A_4\rho)\,\Gamma_p(B_3\rho^{-1})\,\Gamma_p(B_4\rho^{-1}),
\end{equation}
where $A_3A_4B_3B_4=\abs{\cdot}^{1-\langle t\rangle}$. Then the integral $M_t\alpha$ is again of the form \eqref{pentagon}, and one finds that $\beta$ is also a product of four gamma functions,
\begin{equation}\label{seedbeta}
\beta(\pi)=(A_3A_4)(-1)\prod_{i,j\in\{3,4\}}\Gamma_p(A_iB_j)\;\prod_{i=3}^4\Gamma_p\big(\abs{\cdot}^{t_1}A_i\pi\big)\,\Gamma_p\big(\abs{\cdot}^{t_2}B_i\pi^{-1}\big).
\end{equation}
We multiply both sides of $\beta=M_t\alpha$ by the function $\Gamma_p(A_1\pi)\Gamma_p(A_2\pi)\Gamma_p(B_1\pi^{-1})\Gamma_p(B_2\pi^{-1})$, where $A_1A_2B_1B_2=\abs{\cdot}^{1-\langle t\rangle}$, and integrate over $\pi$. The resulting double integral can be computed in two different orders. In each order the pentagon identity is used once, and one obtains a relation between two integrals of the following form
\begin{equation}\label{J44}
J(a;b)=\int d\mu(\pi)\prod_{i=1}^{4}\Gamma_p(a_i\pi)\,\Gamma_p(b_i\pi^{-1}),\qquad \prod_{i=1}^4a_ib_i=\abs{\cdot}^2 .
\end{equation}
This integral contains four gamma functions with $\pi$ and four gamma functions with $\pi^{-1}$, and it cannot be evaluated by the pentagon identity.

We write $a_i=\abs{\cdot}^{\alpha_i}\chi_i$ and $b_i=\abs{\cdot}^{\beta_i}\eta_i$, where the characters satisfy
\begin{equation}\label{charcond}
\chi_1\chi_2\eta_1\eta_2=1,\qquad \chi_3\chi_4\eta_3\eta_4=1,
\end{equation}
and put $\theta=1-(\alpha_1+\alpha_2+\beta_1+\beta_2)$. We choose $t=(\theta/2,\theta/2)$, $A_i=a_i$, $B_i=b_i$ for $i=1,2$ and $A_i=a_i\abs{\cdot}^{-\theta/2}$, $B_i=b_i\abs{\cdot}^{-\theta/2}$ for $i=3,4$. Then one obtains the following result.
\begin{proposition}\label{prop:transf}
Let $\theta>0$, $\alpha_i,\beta_i>0$ for $i=1,2$ and $\alpha_i,\beta_i>\theta/2$ for $i=3,4$. Then the integral \eqref{J44} satisfies the transformation formula
\begin{equation}\label{transf}
(\chi_3\chi_4)(-1)\prod_{i,j\in\{3,4\}}\Gamma_p\big(a_ib_j\abs{\cdot}^{-\theta}\big)\,J(a;b)
=(\chi_1\chi_2)(-1)\prod_{i,j\in\{1,2\}}\Gamma_p(a_ib_j)\,J(a';b'),
\end{equation}
where $a'_i=a_i\abs{\cdot}^{\theta/2}$, $b'_i=b_i\abs{\cdot}^{\theta/2}$ for $i=1,2$ and $a'_i=a_i\abs{\cdot}^{-\theta/2}$, $b'_i=b_i\abs{\cdot}^{-\theta/2}$ for $i=3,4$.
\end{proposition}
\noindent Under these conditions all gamma functions in the double integral have exponents with positive real parts, and a simple counting of the characters of a given conductor shows that the double integral is absolutely convergent. The derivation uses the pentagon identity for ramified characters, which is proved in Appendix~\ref{app:pentproof}. We have checked \eqref{transf} numerically at $p=3,5,7$ for characters of conductor up to one, with relative accuracy of $10^{-8}$ or better. The formula \eqref{transf} also holds for $\theta<0$. Indeed, the transformation $(a;b)\to(a';b')$ is an involution. It changes the sum $\alpha_1+\alpha_2+\beta_1+\beta_2$ from $1-\theta$ to $1+\theta$, i.e.\ $\theta'=-\theta$, and a second transformation gives back $(a;b)$. Now let $\theta<0$, $\alpha_i,\beta_i>-\theta/2$ for $i=1,2$ and $\alpha_i,\beta_i>0$ for $i=3,4$, with the same conditions \eqref{charcond}. Then the primed parameters satisfy the conditions of Proposition~\ref{prop:transf} with $\theta'>0$. Applying the proposition to them and using the reflection formula \eqref{reflection} for the gamma functions in front of $J$, one obtains \eqref{transf} with the two sides exchanged.

It is interesting to note that the ramified characters contribute to the integral \eqref{J44} even when all parameters are unramified. Indeed, in this case every character of conductor exponent $f\ge1$ contributes $p^{-2f}$, and the sum over these characters gives
\begin{equation}
\sum_{f\ge1}N_f\,p^{-2f}=\frac{p^2-p-1}{p^3} .
\end{equation}
The remaining integral over the unramified characters is a finite sum of residues. Therefore for unramified parameters \eqref{transf} becomes an identity of rational functions of $p^{-\alpha_i}$ and $p^{-\beta_i}$, which can be checked by exact computer algebra. Without the above contribution of the ramified characters this identity does not hold.

\section{The tetrahedral weight and the \texorpdfstring{$2$-$3$}{2-3} move}\label{sec:tet}

In this section, we introduce the tetrahedral weight and show that it satisfies the $2$-$3$ move. Consider an ideal tetrahedron $T$ with ordered vertices $0<1<2<3$ and orientation sign $\sigma_T=\pm1$. Its edges are grouped into three pairs of opposite edges,
\begin{equation}
P_1=\{01,23\},\qquad P_2=\{02,13\},\qquad P_3=\{03,12\}.
\end{equation}
We attach a unitary character $x_e$ to each edge $e$ and put $s_k=\prod_{e\in P_k}x_e$. A shape structure assigns to the pairs the angles $\alpha_1,\alpha_2,\alpha_3>0$ with $\alpha_1+\alpha_2+\alpha_3=1$, and the dihedral angle at the edges of $P_k$ is $\pi\alpha_k$. The weight of the tetrahedron is defined as
\begin{equation}\label{weight}
W(T)=\prod_{e\subset T}x_e(-1)\;
\prod_{k=1}^3\Gamma_p\Big(\abs{\cdot}^{\alpha_k}\big(s_{k+1}/s_{k+2}\big)^{\sigma_T}\Big),
\end{equation}
with cyclic indices. The three arguments multiply to $\abs{\cdot}$, so that \eqref{weight} is the $p$-adic analogue of the symmetric beta function \eqref{betasign}. Even permutations of the vertices permute the pairs cyclically together with the angles, while odd permutations in addition reverse the orientation and therefore invert the character ratios. The first factor in \eqref{weight} is a sign gauge. Without this factor the $2$-$3$ move below holds only up to a sign depending on the boundary characters. The labeling of the edges and angles is shown in Figure~\ref{fig:tet}.

\begin{figure}[t]\centering
\begin{tikzpicture}[scale=1.35,line width=0.9pt,
  lab/.style={fill=white,inner sep=1.2pt,font=\small},
  vtx/.style={circle,fill,inner sep=1.3pt}]
\coordinate (v0) at (0,0); \coordinate (v1) at (3.6,-0.25);
\coordinate (v2) at (1.5,2.9); \coordinate (v3) at (1.95,0.95);
\fill[gray!8] (v0)--(v1)--(v2)--cycle;
\draw[blue!70!black,dashed,line width=0.7pt] (v2)--(v3) node[lab,pos=0.45]{$\alpha_1$};
\draw[red!70!black,dashed,line width=0.7pt] (v1)--(v3) node[lab,pos=0.5]{$\alpha_2$};
\draw[green!45!black,dashed,line width=0.7pt] (v0)--(v3) node[lab,pos=0.5]{$\alpha_3$};
\draw[blue!70!black] (v0)--(v1) node[lab,pos=0.5]{$\alpha_1$};
\draw[red!70!black] (v0)--(v2) node[lab,pos=0.5]{$\alpha_2$};
\draw[green!45!black] (v1)--(v2) node[lab,pos=0.55]{$\alpha_3$};
\node[vtx,label=left:$0$] at (v0) {}; \node[vtx,label=right:$1$] at (v1) {};
\node[vtx,label=above:$2$] at (v2) {}; \node[vtx,label={[label distance=1pt]below:$3$}] at (v3) {};
\begin{scope}[xshift=5.0cm,yshift=1.45cm,font=\small]
\draw[gray!60,rounded corners,line width=0.5pt] (-0.15,-0.95) rectangle (3.55,0.95);
\node[anchor=west,blue!70!black] at (0,0.55) {$P_1=\{01,23\}$: angle $\pi\alpha_1$};
\node[anchor=west,red!70!black] at (0,0) {$P_2=\{02,13\}$: angle $\pi\alpha_2$};
\node[anchor=west,green!45!black] at (0,-0.55) {$P_3=\{03,12\}$: angle $\pi\alpha_3$};
\end{scope}
\end{tikzpicture}
\caption{An ideal tetrahedron with ordered vertices. Opposite edges carry the same dihedral angle $\pi\alpha_k$, and the three pairs $P_1$, $P_2$, $P_3$ are shown in different colors. Dashed edges lie behind. Every edge $e$ carries a unitary character $x_e$. The $k$-th gamma function in \eqref{weight} depends on the angle $\alpha_k$ and on the characters of the other two pairs.}\label{fig:tet}
\end{figure}
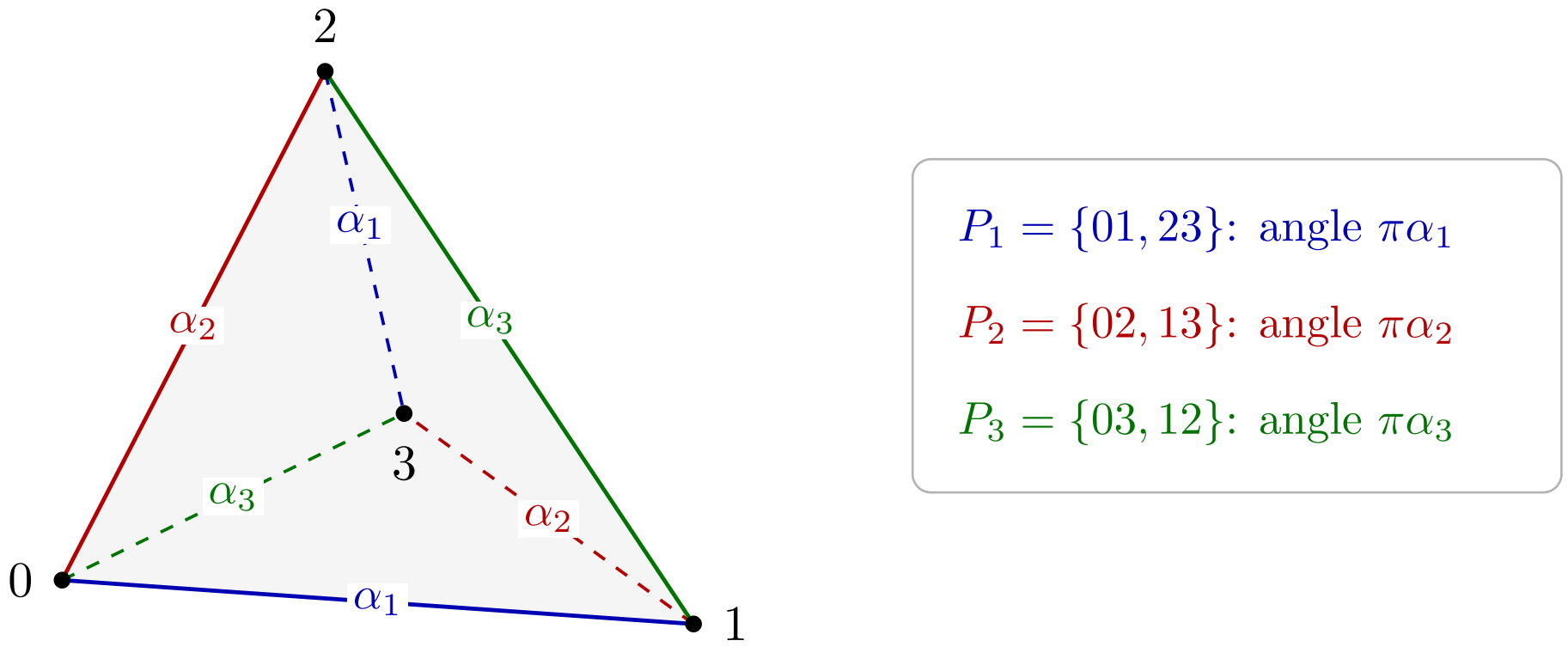

\begin{figure}[t]\centering
\begin{tikzpicture}[line width=0.8pt,vlab/.style={font=\small},vtx/.style={circle,fill,inner sep=1.2pt},
  pic/.style={}]
\foreach \xs/\sh in {0/1,6.2/0}{
\begin{scope}[xshift=\xs cm]
\coordinate (a0) at (0,0); \coordinate (a2) at (2.6,-0.35); \coordinate (a4) at (0.95,0.75);
\coordinate (a1) at (1.25,2.3); \coordinate (a3) at (1.25,-2.1);
\ifnum\sh=1 \fill[gray!25] (a0)--(a2)--(a4)--cycle; \fi
\draw[dashed,line width=0.6pt] (a4)--(a0) (a4)--(a2) (a4)--(a1) (a4)--(a3);
\draw (a0)--(a1)--(a2)--(a3)--cycle; \draw (a0)--(a2);
\ifnum\sh=0 \draw[red!70!black,line width=1.6pt] (a1)--(a3); \fi
\node[vtx,label=left:$0$] at (a0) {}; \node[vtx,label=above:$1$] at (a1) {};
\node[vtx,label=right:$2$] at (a2) {}; \node[vtx,label=below:$3$] at (a3) {};
\node[vtx,fill=gray!70!black,label={[gray!30!black,label distance=-1pt]140:$4$}] at (a4) {};
\end{scope}}
\node[font=\small] at (1.25,3.15) {two tetrahedra};
\node[font=\small] at (7.45,3.15) {three tetrahedra around the edge $13$};
\node at (1.25,-3.1) {$W[0124]\,W[0234]$};
\node at (7.45,-3.1) {$\cp^{-1}\!\int d\mu(x_{13})\,W[0123]\,W[0134]\,W[1234]$};
\draw[{Stealth}-{Stealth},thick] (3.55,0.1)--(5.35,0.1) node[midway,above]{$2$-$3$};
\node[red!70!black,font=\small] (x) at (5.75,-1.55) {$x_{13}$};
\draw[red!70!black,line width=0.5pt] (x.east) -- (7.45,-1.15);
\end{tikzpicture}
\caption{The $2$-$3$ move \eqref{23move}. On the left, two tetrahedra are glued along the shaded face $024$. On the right, the same bipyramid is divided into three tetrahedra around the new edge $13$, and the character $x_{13}$ on this edge is integrated out.}\label{fig:23}
\end{figure}
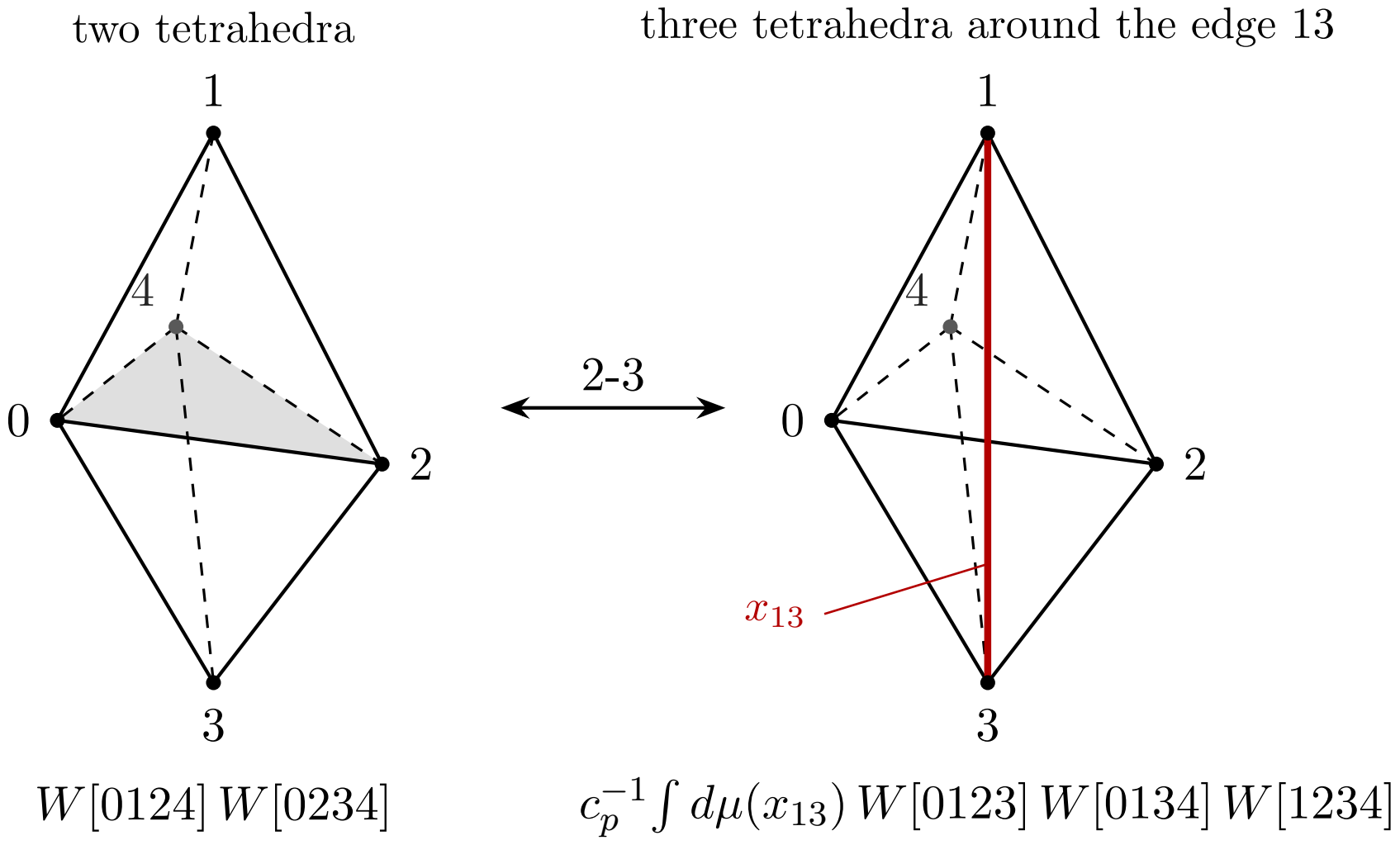

Now consider the boundary of the 4-simplex with vertices $0,\dots,4$. The three tetrahedra $[0123]$, $[0134]$, $[1234]$ share the edge $13$, and the two tetrahedra $[0124]$, $[0234]$ have the same boundary (see Figure~\ref{fig:23}). We orient all of them compatibly with the oriented $2$-$3$ move. Let $(a_i,b_i,c_i)$, $i=0,1,2$, be the angles of the three tetrahedra, with the balancing condition
\begin{equation}\label{localbalance}
b_0+c_1+b_2=2
\end{equation}
around the edge $13$, and assign the angles
\begin{equation}\label{localangles}
(a_0+a_1,\ b_1+c_2,\ a_2+c_0),\qquad (a_1+a_2,\ b_1+c_0,\ a_0+c_2)
\end{equation}
to $[0124]$ and $[0234]$. Note that each triple sums to one.
\begin{proposition}[$2$-$3$ move]\label{prop:23}
With the above angles, the tetrahedral weights satisfy
\begin{equation}\label{23move}
\cp^{-1}\int d\mu(x_{13})\;W[0123]\,W[0134]\,W[1234]=W[0124]\,W[0234]
\end{equation}
for all characters on the boundary edges.
\end{proposition}
\noindent\textit{Proof.} The statement follows from \eqref{pentagon} in three steps.
\begin{itemize}
\item The character $x_{13}$ enters six gamma functions, three with each sign of its exponent. The corresponding real exponents are $(a_0,b_1,a_2)$ and $(c_0,a_1,c_2)$, and by the balancing condition the sum of these six exponents is one. Hence the left-hand side of \eqref{23move} is the left-hand side of \eqref{pentagon} times the three gamma functions which do not contain $x_{13}$.
\item On the right-hand side of \eqref{pentagon}, the six off-diagonal terms $\Gamma_p(a_ib_j)$, $i\neq j$, are exactly the six gamma functions of $W[0124]W[0234]$ with the angles given above. The three diagonal terms cancel the $x_{13}$-independent gamma functions by the reflection formula \eqref{reflection}.
\item The remaining character signs cancel against the sign gauge, since every boundary edge belongs to an odd number of the five tetrahedra.\footnote{We have also checked \eqref{23move} directly, without using \eqref{pentagon}, at $p=3,5$ with random boundary characters of conductor up to two and random admissible angles, with relative accuracy of about $10^{-12}$.}
\end{itemize}

As one can see, the local move is a direct consequence of the pentagon identity. To pass to a global state integral, one has to deal in addition with the gauge freedom and with the convergence of the sum over characters. We discuss these questions in the next section.

\paragraph{Relation to the Garoufalidis-Kashaev weight.}
The weight \eqref{weight} is the $p$-adic case of the tetrahedral weight of the edge-type state integral of \cite{Garoufalidis:2023dhd}. The latter is built from the function $h_{a,c}$ of two characters, which is defined there for any local field. Writing the angles as $a=(\dot a,\ddot a)$ and $c=(\dot c,\ddot c)$, for $F=\Q_p$ this function reads\footnote{Here we use the measure $dy/\abs{y}$ on $\Q_p^\times$, as in that paper.}
\begin{equation}\label{GKbeta}
h_{a,c}(\chi,\gamma)=\frac{\chi(\ddot c)}{\gamma(\ddot a)}\,
B_p\big(\abs{\cdot}^{\dot c}\gamma^{-1},\ \abs{\cdot}^{\dot a}\chi^{-1}\big).
\end{equation}
For a positively oriented tetrahedron put $A=\abs{\cdot}^{\alpha_1}s_2/s_3$, $B=\abs{\cdot}^{\alpha_2}s_3/s_1$ and $C=\abs{\cdot}(AB)^{-1}$. Taking $a=(\alpha_2,1)$, $c=(\alpha_1,1)$, $\chi=s_1/s_3$ and $\gamma=s_3/s_2$, one finds
\begin{equation}\label{GKweight}
W(T)=C(-1)\prod_{e\subset T}x_e(-1)\;h_{(\alpha_2,1),(\alpha_1,1)}(s_1/s_3,\,s_3/s_2).
\end{equation}
In that paper the function $h_{a,c}$ is computed explicitly for $F=\mathbb R$, where it is a product of three Euler gamma functions, and the corresponding state integral is studied in detail. The relation \eqref{GKweight} shows that the state integral considered below is its counterpart for $F=\Q_p$. A complete comparison would also require matching the orientations, the peripheral parameters and the gauge quotient, which we do not attempt here.

\section{From characters to gluing curves}\label{sec:state}

In this section, we define the state integral and discuss two ways to give it a meaning, the summation over conductors and the integral over the gluing curve. Let $\mathcal T$ be an ideal triangulation of an oriented one-cusped 3-manifold with $n$ tetrahedra and hence $n$ edges, equipped with a balanced angle structure, i.e.\ positive angles summing to one in each tetrahedron and to two around each edge. The product of the weights is invariant under the simultaneous shift $x_e\to x_e\chi$ of all edge characters. Therefore we fix one edge character $x_{e_0}=1$ and write
\begin{equation}\label{state}
Z_p^{\mathrm{char}}(\mathcal T)=\int\prod_{e\neq e_0}\frac{d\mu(x_e)}{\cp}\;\prod_{T\in\mathcal T}W(T).
\end{equation}
This expression is formal. To give it a meaning, we introduce a conductor cutoff. In $Z^{\mathrm{char}}_{p,K}$ the unitary characters of $\Z_p^\times$ are restricted to those trivial on $1+p^K\Z_p$, while the unramified parameters are integrated over the full circle in \eqref{measures}. Then we let $K\to\infty$ whenever the limit exists.

\subsection{The sum over conductors for the figure-eight knot}\label{sec:cond41}

For the standard two-tetrahedron triangulation of the figure-eight knot complement there is one free edge character $x$, and \eqref{state} reads
\begin{equation}\label{fig8}
Z_p^{\mathrm{char}}(4_1)=\cp^{-1}\int d\mu(x)\;
\Gamma_p(\alpha_1x)\Gamma_p(\alpha_2x^{-2})\Gamma_p(\alpha_3x)\,
\Gamma_p(\beta_1x)\Gamma_p(\beta_2x^{-2})\Gamma_p(\beta_3x),
\end{equation}
where $\alpha x$ stands for $\abs{\cdot}^{\alpha}x$, $(\alpha_i)$ and $(\beta_i)$ are the angles of the two tetrahedra, and the edge equation is
\begin{equation}\label{edge41}
\alpha_1+\beta_1=\alpha_3+\beta_3 .
\end{equation}
First, we look at the absolute convergence. For a unit character $\omega$ of conductor exponent $f\ge2$ the square $\omega^2$ has the same conductor, since $p$ is odd, and by \eqref{gamma} the product of the six gamma functions has absolute value $p^{-f}$. Indeed, the exponents add up to two, and each of the six Gauss sums contributes $p^{-f/2}$. Hence every conductor level $f\ge2$ contributes
\begin{equation}
\cp^{-1}N_f\,p^{-f}=\frac{p-1}{p}
\end{equation}
to the integral of the absolute value, and \eqref{fig8} is not absolutely convergent.

Therefore we sum complete conductor levels. For a unit character $\omega$ of exact conductor exponent $f\ge2$ and $x=\omega\abs{\cdot}^{it}$, the product of the six gamma functions in \eqref{fig8} can be computed in closed form,
\begin{equation}\label{sixgamma}
\Gamma_p(\alpha_1x)\Gamma_p(\alpha_2x^{-2})\Gamma_p(\alpha_3x)\,
\Gamma_p(\beta_1x)\Gamma_p(\beta_2x^{-2})\Gamma_p(\beta_3x)=\Big(\frac{-1}{p}\Big)^f p^{-f}\,\omega(16)^{-1},
\end{equation}
see Appendix~\ref{app:jacobi}. Summing over the characters of a given conductor, one finds that all conductor levels $f\ge3$ vanish identically, and the level $f=2$ contributes $-1/p$ for $p=3,5$ and zero otherwise. Thus the conductor sum \eqref{fig8} stabilizes at $K=2$ in spite of the absolute divergence. Evaluating the remaining levels $f=0,1$ at equal angles $\alpha_i=\beta_i=1/3$, we find
\begin{equation}
Z_p^{\mathrm{char}}(4_1)=\tfrac43,\ \tfrac45,\ \tfrac87,\ \tfrac{16}{11}\qquad\text{for }p=3,5,7,11,
\end{equation}
in agreement with the curve computation of Section~\ref{sec:examples}. In Section~\ref{sec:limit41} we give a simple explanation of this stabilization and of the number $16$ in \eqref{sixgamma}.

For larger triangulations the situation can be different, since the simultaneous cutoff of several edge characters need not stabilize. For the three-tetrahedron triangulation of $4_1$, Section~\ref{sec:limit3} gives an exact correction of order $p^{-K}$ for $p>3$ and numerical evidence of convergence to $4/3$ at $p=3$.

\subsection{The state integral as an integral over the gluing curve}\label{sec:curve}

We apply \eqref{betasign} to each tetrahedron, with a shape variable $u_T\in\Q_p$ as integration variable of the beta integral. We denote by $c^{(k)}_{T,e}$ the exponent of $x_e$ in the $k$-th gamma argument of $W(T)$ and by $m_T(e)$ the number of edges of $T$ identified with $e$. The character-dependent part of the integrand is $\prod_ex_e(G_e(u))$, where
\begin{equation}\label{gluing}
G_e(u)=s_e\prod_Tu_T^{\,c^{(1)}_{T,e}}(1-u_T)^{\,c^{(2)}_{T,e}},\qquad
s_e=(-1)^{\sum_T\left(m_T(e)+c^{(3)}_{T,e}\right)}.
\end{equation}
The signs $s_e$ come from $C(-1)$ in \eqref{betasign} and from the sign gauge. The integration over the edge characters now imposes the gluing equations. By \eqref{delta} one obtains
\begin{equation}\label{curve}
Z_p^{\mathrm{curve}}(\mathcal T)=\int_{\Omega}\rho_\alpha(u)\prod_{e\neq e_0}\delta\big(G_e(u)-1\big)\prod_Tdu_T,
\qquad
\rho_\alpha(u)=\prod_T\abs{u_T}^{\alpha_{T,1}-1}\abs{1-u_T}^{\alpha_{T,2}-1},
\end{equation}
where $\Omega=(\Q_p\setminus\{0,1\})^n$. The factors $\cp$ in \eqref{delta} cancel those in \eqref{state}.\footnote{The delta functions restrict the integral to the curve defined by the gluing equations, i.e.\ to the $\Q_p$-points of the deformation variety considered by Tillmann \cite{Tillmann:2005}. On a smooth one-dimensional component the induced measure is the ambient density divided by the absolute value of a nonvanishing $(n-1)\times(n-1)$ minor of the Jacobian of the $G_e$. Where this minor vanishes, one uses another minor or another coordinate. Degenerate shapes are removed by saturation with respect to $\prod_Tu_T(1-u_T)$. The geometric component, its singular points and its ideal points have to be analyzed separately in each example. For real angles the density is positive, so that \eqref{curve} is a positive measure on the curve and Tonelli's theorem applies.}

For the figure-eight knot a representation of this form was obtained by Garoufalidis and Kashaev. In \cite{Garoufalidis:2023dhd} the edge-type partition function over an arbitrary local field $F$ is written as
\begin{equation}\label{GK147}
\int_{F^2}\delta_F\big((xu)^2-(1-x)(1-u)\big)\,
\Big\|\frac{1-x}{x^2}\Big\|^{\dot\mu}\,\|xu\|^{\dot\lambda}\,dx\,du ,
\end{equation}
and for $F=\mathbb R$ it is evaluated as a period of an elliptic curve. After the change of variables $x=1/w_1$, $u=1/w_2$ the curve in \eqref{GK147} becomes $w_1(1-w_1)w_2(1-w_2)=1$, which is the gluing curve of Section~\ref{sec:41curve}. Here the representation \eqref{curve} follows for any triangulation from the explicit weight \eqref{weight}, which also fixes the signs $s_e$. The stationary points of the hyperbolic state integrals are the solutions of the gluing equations as well \cite{EllegaardAndersen:2011vps}. In the $p$-adic case, however, the gluing equations appear exactly.

The passage from \eqref{state} to \eqref{curve} is exact at finite cutoff. By orthogonality, for $K\ge1$,
\begin{equation}\label{cutoffcurve}
Z^{\mathrm{char}}_{p,K}=p^{K(n-1)}\int_\Omega\rho_\alpha(u)\prod_{e\neq e_0}\mathbf 1_{\{G_e(u)\in1+p^K\Z_p\}}\prod_Tdu_T,
\end{equation}
where the finite character sum and the absolutely convergent beta integrals can be interchanged. The limit $K\to\infty$ is the subtle step. One has to show that the approximate delta functions in \eqref{cutoffcurve} converge to the induced measure on the curve. This condition can be reformulated as follows. Changing the variables in \eqref{cutoffcurve} from the shapes to the values $g_e=G_e(u)$ and one remaining coordinate on the fibers, one obtains
\begin{equation}\label{fiber}
Z^{\mathrm{char}}_{p,K}=p^{K(n-1)}\int_{\{g_e\in1+p^K\Z_p\}}h(g)\prod_{e\neq e_0}dg_e,
\end{equation}
where $h(g)$ is the integral of the induced measure over the curve $\{G_e(u)=g_e\}$, so that $Z^{\mathrm{curve}}_p=h(1)$. Thus the character integral with the cutoff is the average of $h$ over a small ball, and it converges to the curve integral if $h$ is continuous at $g=1$. In Section~\ref{sec:limit41} we show that this is the case for the two-tetrahedron triangulations of $4_1$ and $m003$, and in Section~\ref{sec:limit3} we consider the three-tetrahedron triangulation of $4_1$. In general we keep the notation $Z^{\mathrm{char}}_p$ and $Z^{\mathrm{curve}}_p$ apart.

For a large class of triangulations the limit can be controlled. In Appendix~\ref{sec:nondeg} we introduce a nondegeneracy condition for the gluing equations at the degenerate shapes, which can be checked by computer algebra, and prove the following statement.
\begin{theorem}\label{thm:stab}
Let the gluing equations of $\mathcal T$ be nondegenerate in the sense of Appendix~\ref{sec:nondeg}, and let the angles be positive. Then there exists $K_0$ such that
\begin{equation}\label{stab}
Z^{\mathrm{char}}_{p,K}(\mathcal T)=Z^{\mathrm{curve}}_p(\mathcal T)\qquad\text{for all }K\ge K_0 .
\end{equation}
\end{theorem}
\noindent In particular, the character integral exists and coincides with the curve integral, and the latter is finite. Thus the sum over conductors stabilizes, as for the figure-eight knot in Section~\ref{sec:cond41}. The standard triangulations of $4_1$, $m003$ and $5_2$ are nondegenerate, while the three-tetrahedron triangulation of $4_1$ is not (see Appendix~\ref{sec:nondeg}).

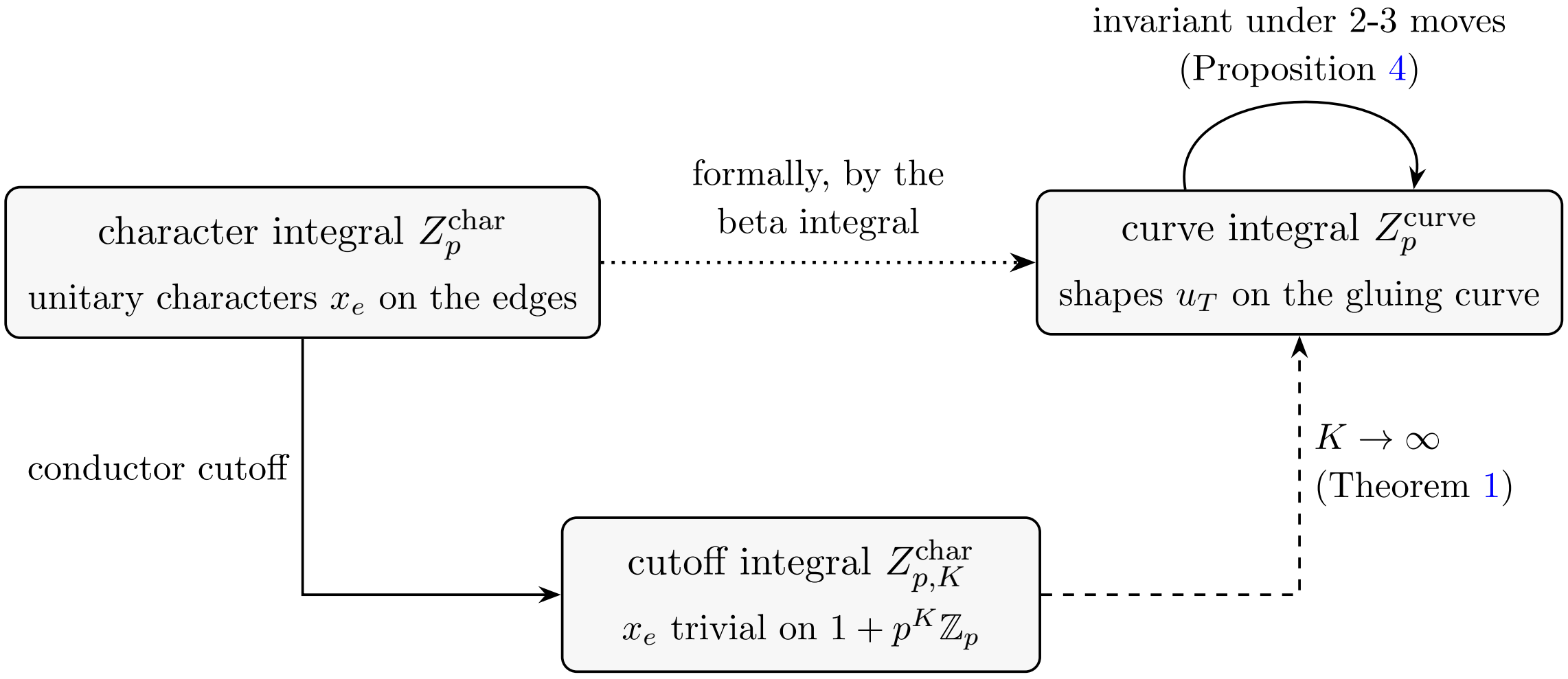
\begin{figure}[t]\centering
\begin{tikzpicture}[>={Stealth},box/.style={draw,rounded corners,align=center,inner sep=6pt,minimum width=4.6cm,fill=gray!6},line width=0.7pt]
\node[box] (char) at (0,0) {character integral $Z^{\mathrm{char}}_p$\\[1mm] \small unitary characters $x_e$ on the edges};
\node[box] (curve) at (9.6,0) {curve integral $Z^{\mathrm{curve}}_p$\\[1mm] \small shapes $u_T$ on the gluing curve};
\node[box] (cut) at (4.8,-3.2) {cutoff integral $Z^{\mathrm{char}}_{p,K}$\\[1mm] \small $x_e$ trivial on $1+p^K\Z_p$};
\draw[->,dotted,line width=0.9pt] (char) -- node[above=2pt,align=center,font=\small]{formally, by the\\ beta integral} (curve);
\draw[->] (char.south) |- node[pos=0.25,left,font=\small]{conductor cutoff} (cut.west);
\draw[->,dashed] (cut.east) -| node[pos=0.75,right,align=left,font=\small]{$K\to\infty$\\ (Theorem~\ref{thm:stab})} (curve.south);
\draw[->] ($(curve.north)+(-1.1,0)$) .. controls +(-0.2,1.1) and +(0.2,1.1) .. ($(curve.north)+(1.1,0)$)
  node[pos=0.5,above,font=\small,align=center]{invariant under $2$-$3$ moves\\ (Proposition~\ref{prop:inv23})};
\end{tikzpicture}
\caption{Three forms of the partition function. At finite $K$ the cutoff integral is exactly an integral over the shapes with approximate delta functions \eqref{cutoffcurve}. For the two-tetrahedron triangulations of $4_1$ and $m003$ the cutoff integral is equal to the curve integral for $K\ge2$. For the three-tetrahedron triangulation of $4_1$ and $p>3$ it converges to the curve integral like $p^{-K}$, see \eqref{ZK3}. For nondegenerate gluing equations the cutoff integral is equal to the curve integral for all sufficiently large $K$, see \eqref{stab}. The curve integral itself is invariant under the $2$-$3$ move, provided that the condition of Proposition~\ref{prop:inv23} holds.}\label{fig:flow}
\end{figure}

The invariance of the curve integral under the $2$-$3$ move is a separate question, which does not involve the limit $K\to\infty$. In Appendix~\ref{sec:23curve} we prove the following statement by a change of the shape variables.
\begin{proposition}\label{prop:inv23}
Let $\mathcal T'$ be obtained from $\mathcal T$ by a $2$-$3$ move, and assume that no one-dimensional component of the gluing curve of $\mathcal T$ consists of points where the three new tetrahedra are flat. Then
\begin{equation}\label{inv23}
Z_p^{\mathrm{curve}}(\mathcal T')=Z_p^{\mathrm{curve}}(\mathcal T)
\end{equation}
for balanced angle structures matched by \eqref{localbalance} and \eqref{localangles}, with the induced measure on the smooth one-dimensional locus.
\end{proposition}
\noindent The relation between the different forms of the partition function is summarized in Figure~\ref{fig:flow}.

\section{The figure-eight knot and the elliptic curve 15a8}\label{sec:examples}

In this section, we study the figure-eight knot in detail. We evaluate the curve integral in closed form, compare it with the result for the real numbers, compute its dependence on the dihedral angles, and finally compare the curve integral with the character integral.

\subsection{The gluing curve and the invariant differential}\label{sec:41curve}

For the figure-eight knot the signs of the two tetrahedra cancel and the single gluing equation is
\begin{equation}\label{F41}
G(u,v)=\frac{uv}{(1-u)^2(1-v)^2}=1,\qquad F(u,v)=uv-(1-u)^2(1-v)^2 .
\end{equation}
We put $D=(1-u)^2(1-v)^2$ and replace $\delta(G-1)$ by $\abs{D}\delta(F)$. At equal angles $\alpha_i=\beta_i=1/3$ the density becomes $\abs{uv}^{-2/3}\abs{(1-u)(1-v)}^{4/3}$, which is equal to one on the curve. The measure is therefore $du\,dv\,\delta(F)$, i.e.\ $|du/F_v|_p$ on a chart where $F_v\neq0$.

One can easily check that the change of variables
\begin{equation}\label{birational}
x=u-1,\qquad y=(1-u)^2(v-1)-u
\end{equation}
satisfies
\begin{equation}
y^2+xy+y-x^3-x^2=-(1-u)^2F(u,v),
\end{equation}
and is birational, with inverse $u=x+1$, $v=1+(y+x+1)/x^2$ for $x\neq0$. Hence the smooth projective model of the gluing curve is the elliptic curve
\begin{equation}\label{E41}
E:\quad y^2+xy+y=x^3+x^2,\qquad \Delta=-15,\quad j=-\tfrac1{15},
\end{equation}
which is 15a8 in Cremona's notation.\footnote{This is the curve 15.a7 in the LMFDB \cite{LMFDB15a8} (see also \cite{Fujii:2005,Sengun:2014}).} Since $2y+x+1=-F_v$ identically,
\begin{equation}\label{differential}
\Big|\frac{du}{F_v}\Big|_p=\Big|\frac{dx}{2y+x+1}\Big|_p=|\omega_E|_p
\end{equation}
is the absolute value of the minimal invariant differential of $E$. The gluing curve misses the four points $(u,v)=(0,1),(1,0),(\infty,1),(1,\infty)$ of the smooth compactification. Under \eqref{birational} they go to $(-1,0)$, $(0,-1)$, the point at infinity $O$ and $(0,0)$, respectively, which are exactly the four points of $E(\Q)\cong\Z/4\Z$. This agrees with the description of the degenerations of the hyperbolic structure of the figure-eight knot complement by points of finite order, found by Fujii \cite{Fujii:2005}. Finitely many points do not change the mass of $|\omega_E|_p$.

For the minimal invariant differential Weil's formula \cite{Weil:1982} gives
\begin{equation}\label{weils}
\int_{E(\Q_p)}|\omega_E|_p=c_p(E)\,L_p(E,1)^{-1},
\end{equation}
where $c_p(E)$ is the Tamagawa number of $E$ at $p$, not to be confused with $\cp=1-p^{-1}$.\footnote{Let $E^0(\Q_p)$ be the subgroup of $E(\Q_p)$ which consists of the points whose reduction modulo $p$ is a nonsingular point of the reduction of a minimal model of $E$. The Tamagawa number is the finite index $c_p(E)=[E(\Q_p):E^0(\Q_p)]$. It is equal to one at the primes of good reduction, and the product of the Tamagawa numbers over all bad primes enters the Birch and Swinnerton-Dyer formula.} At good primes the right-hand side is $\#E(\F_p)/p$. At $p=3,5$ the discriminant of \eqref{E41} has valuation one, the reduction is multiplicative of type $I_1$ and $c_p(E)=1$. As a result, we obtain the following statement.
\begin{theorem}\label{thm:fig8}
For every odd prime $p$ the curve integral of the figure-eight knot at equal angles is equal to the inverse local $L$-factor of the elliptic curve $E=15a8$,
\begin{equation}\label{fig8L}
Z_p^{\mathrm{curve}}(4_1;0,0)=L_p(E,1)^{-1}=
\begin{cases}
\dfrac{\#E(\F_p)}{p}=1-\dfrac{a_p}{p}+\dfrac1p,& p\neq3,5,\\[3mm]
1-\dfrac{a_p}{p},& p=3,5.
\end{cases}
\end{equation}
\end{theorem}
\noindent Here $(0,0)$ refers to the equal-angle point $\mu=\lambda=0$ in the coordinates \eqref{mulambda} introduced below. The values for the first primes are listed in Table~\ref{tab:41}.\footnote{It matters which curve in the isogeny class is used. The isogenous curve 15a1, $y^2+xy+y=x^3+x^2-10x-10$, has the same $L$-function but different Tamagawa numbers at $3$ and $5$, and it is not birational to the gluing curve.} At good primes \eqref{fig8L} can also be read as a point count, since the number of nondegenerate affine points of the gluing curve over $\F_p$ plus the four ideal points equals $\#E(\F_p)$.

\begin{table}[htbp]\centering\small
\begin{tabular}{lrrrrrrrrrrr}\toprule
$p$&3&5&7&11&13&17&19&23&29&31&37\\\midrule
$p\,Z_p^{\mathrm{curve}}(4_1)$&4&4&8&16&16&16&16&24&32&32&48\\
$a_p(E)$&$-1$&1&0&$-4$&$-2$&2&4&0&$-2$&0&$-10$\\\bottomrule
\end{tabular}
\caption{The figure-eight knot at equal angles, and the coefficients $a_p$ of the elliptic curve 15a8.}\label{tab:41}
\end{table}

\subsection{Comparison with the real place}\label{sec:real41}

It is instructive to compare \eqref{fig8L} with the result of Garoufalidis and Kashaev for the real numbers. At equal angles their partition function of the figure-eight knot is \cite{Garoufalidis:2023dhd}
\begin{equation}\label{GKperiod}
2\int_{-\infty}^1\frac{dx}{\sqrt{(1-x)(1-x+4x^2)}}=5.60241\ldots,
\end{equation}
and the curve $y^2=(1-x)(1-x+4x^2)$ has $j$-invariant $-1/15$. One can check that the minimal model of this curve is \eqref{E41}, and that \eqref{GKperiod} is the real period $\Omega_E=\int_{E(\mathbb R)}|\omega_E|$ of the curve 15a8. Thus for the figure-eight knot the partition functions over $\mathbb R$ and over $\Q_p$ are given by the same expression,
\begin{equation}\label{allplaces}
Z_v(4_1)=\int_{E(\Q_v)}|\omega_E|_v ,
\end{equation}
where $v=\infty$ or $v=p$ is an odd prime, and $\Q_\infty=\mathbb R$. The curve integral makes sense for $p=2$ as well. The relation \eqref{differential} holds identically, and the curve \eqref{E41} has good reduction at $p=2$ with $\#E(\F_2)=4$. Therefore the integral of the measure $du\,dv\,\delta(F)$ over the $\Q_2$-points of the gluing curve is equal to $\#E(\F_2)/2=2=L_2(E,1)^{-1}$, which we have also checked numerically. Thus \eqref{allplaces} holds for $v=2$ if the partition function is defined by the curve integral. In this case all four points of $E(\F_2)$ are the reductions of the ideal points.

\subsection{Angle dependence and ideal points}\label{sec:holo41}

Now we turn on the dihedral angles in \eqref{fig8}. For balanced angles we introduce the following quantities
\begin{equation}\label{anglexieta}
\xi=\alpha_1-\beta_1,\qquad \eta=\frac{\alpha_2-\beta_2}{2},\qquad
M=\frac{u}{(1-u)(1-v)},\qquad H=\frac{1-u}{1-v}.
\end{equation}
Using the edge equation \eqref{edge41} and the gluing equation, one finds that the density in \eqref{curve} is
\begin{equation}\label{weighted}
d\nu_{\xi,\eta}=|\omega_E|_p\,\abs{M}^{\xi}\abs{H}^{\eta},
\end{equation}
so that the third direction in the space of balanced angles drops out pointwise on the curve. The angular weight can also be compared directly with the expression of \cite{Garoufalidis:2023dhd} reproduced in \eqref{GK147}. Denote its integration variables by $x,y$ and put $x=1-u$, $y=1-1/v$. The polynomial $(xy)^2-(1-x)(1-y)$ becomes $-F/v^2$, so its delta function cancels the Jacobian $\abs{v}^{-2}$. On $F=0$ one has $(1-x)/x^2=M/H$ and $xy=-M$. Thus the two weighted measures agree for $\xi=\dot\mu+\dot\lambda$ and $\eta=-\dot\mu$. For the comparison with the holonomies we will also use the following parameters\footnote{Here $\mu$ and $\lambda$ are angular parameters normalized by \eqref{mulambda}, not logarithms of peripheral eigenvalues.}
\begin{equation}\label{mulambda}
\mu=\frac{\xi+\eta}{2},\qquad\lambda=4\eta .
\end{equation}

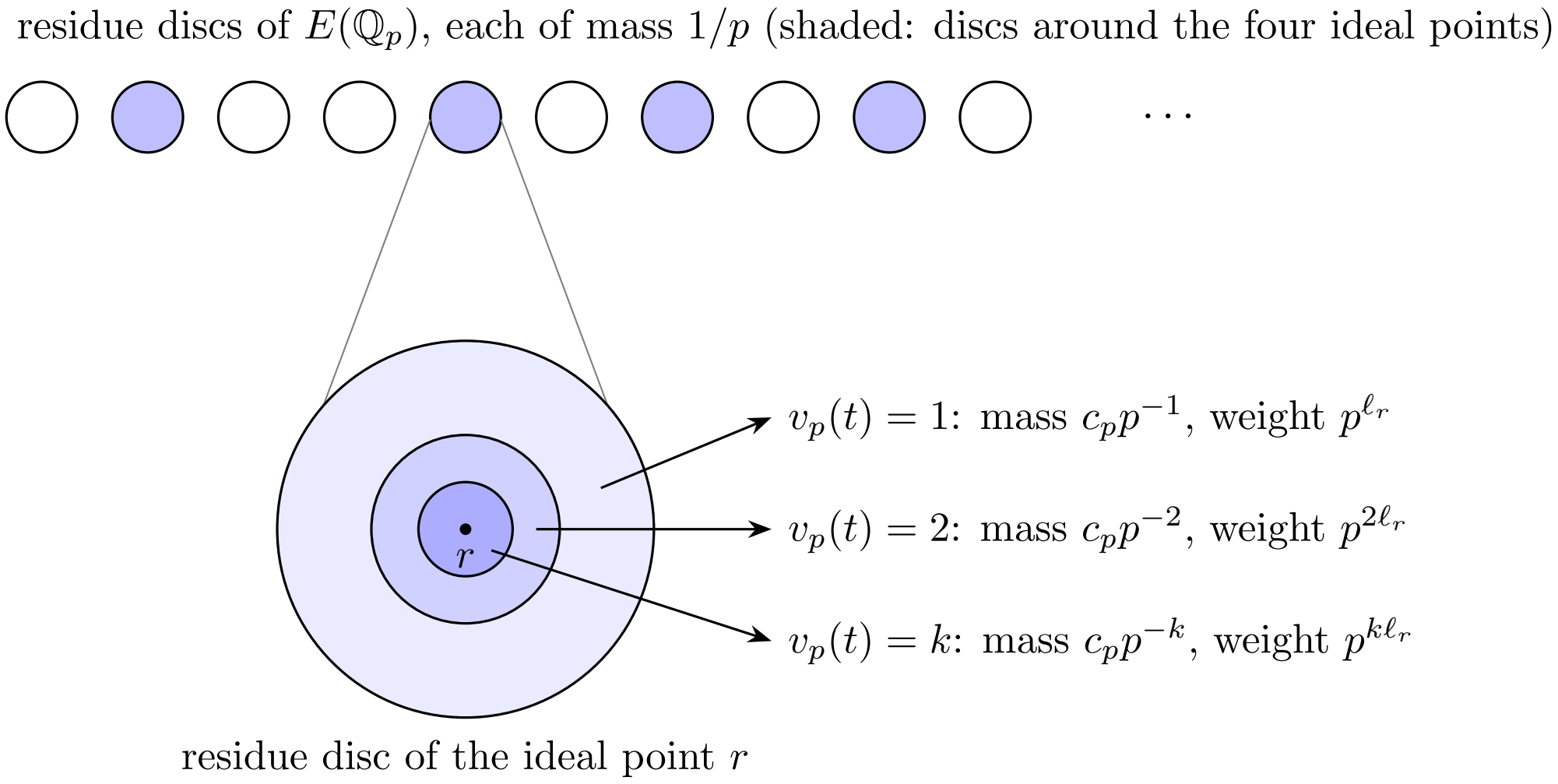
\begin{figure}[t]\centering
\begin{tikzpicture}[line width=0.6pt,>={Stealth}]
\foreach \i in {1,4,6,8} \fill[blue!25] (\i*0.9,0) circle (0.3);
\foreach \i in {0,...,9} \draw (\i*0.9,0) circle (0.3);
\node at (9.6,0) {$\cdots$};
\node[anchor=west,font=\small] at (-0.35,0.75) {residue discs of $E(\Q_p)$, each of mass $1/p$ (shaded: discs around the four ideal points)};
\draw[gray,line width=0.4pt] (3.3,-0.02) -- (2.0,-3.5); \draw[gray,line width=0.4pt] (3.9,-0.02) -- (5.2,-3.5);
\begin{scope}[shift={(3.6,-3.5)}]
\fill[blue!8] (0,0) circle (1.6); \fill[blue!18] (0,0) circle (0.8); \fill[blue!32] (0,0) circle (0.4);
\draw (0,0) circle (1.6) (0,0) circle (0.8) (0,0) circle (0.4);
\fill (0,0) circle (1.4pt); \node[font=\small,below=1pt] at (0,0) {$r$};
\draw[->] (1.15,0.35) -- (2.6,0.95) node[right,font=\small]{$v_p(t)=1$: mass $\cp p^{-1}$, weight $p^{\ell_r}$};
\draw[->] (0.6,0) -- (2.6,0) node[right,font=\small]{$v_p(t)=2$: mass $\cp p^{-2}$, weight $p^{2\ell_r}$};
\draw[->] (0.22,-0.18) -- (2.6,-0.95) node[right,font=\small]{$v_p(t)=k$: mass $\cp p^{-k}$, weight $p^{k\ell_r}$};
\node[font=\small] at (0,-1.95) {residue disc of the ideal point $r$};
\end{scope}
\end{tikzpicture}
\caption{Schematic picture of the measure on $E(\Q_p)$. Outside the four residue discs around the ideal points (shaded), the functions $M$ and $H$ are units and the angle weight is equal to one. Inside the disc around an ideal point $r$, the shells $v_p(t)=k$ carry the mass $\cp p^{-k}$ and the weight $p^{k\ell_r}$. Therefore each ideal point contributes a geometric series to \eqref{holo}.}\label{fig:discs}
\end{figure}

The functions $M$ and $H$ have zeros and poles only at the four ideal points, with orders
\begin{equation}\label{orders}
\begin{array}{c|rrrr}
r&(0,1)&(1,0)&(\infty,1)&(1,\infty)\\\hline
\operatorname{ord}_rM&1&-1&-1&1\\
\operatorname{ord}_rH&-1&1&-3&3
\end{array}
\end{equation}
For instance, near $(0,1)$ one can take $t=1-v$ as local parameter, and then $u$ is $t^2$ times a unit. Near $(\infty,1)$ the function $1/u$ has order two and $1-v$ order one. The four points have distinct nonsingular reductions at every odd prime, including $3$ and $5$. In their residue discs $\omega_E$ is a unit times $dt$, while outside these discs $M$ and $H$ are units. On the shell $v_p(t)=k\ge1$ (see Figure~\ref{fig:discs}) the reference mass is $\cp p^{-k}$ and the angle weight is $p^{k\ell_r}$, where
\begin{equation}
\{\ell_r\}_{r=1}^4=\{\pm(\xi-\eta),\ \pm(\xi+3\eta)\}=\{\pm(2\mu-\lambda/2),\ \pm(2\mu+\lambda/2)\}.
\end{equation}
Summing the geometric series, we obtain the following result.\footnote{\postdisplaypenalty=10000 The right-hand side of \eqref{holo} gives the meromorphic continuation beyond the region $\operatorname{Re}\ell_r<1$. We have compared \eqref{holo} with the conductor sums \eqref{fig8} for the angles $(0.4,0.2,0.4;\,0.3,0.4,0.3)$, $(0.2,0.5,0.3;\,0.3,0.5,0.2)$ and $(0.4,0.3,0.3;\,0.25,0.4,0.35)$ at $p=3,5,7$, and the differences are below $10^{-13}$. For real angles the convergence domain is
\begin{equation}\label{angledomain}
|\xi-\eta|<1,\quad|\xi+3\eta|<1,\qquad\text{equivalently}\qquad 2|\mu|+\tfrac12|\lambda|<1.
\end{equation}
This domain is exactly the projection of the strictly positive balanced angle structures. Indeed, writing $s=\alpha_2+\beta_2$, positivity of all six angles is equivalent to the existence of $s$ with $2|\eta|<s<2-2\max(|\xi|,|\xi+2\eta|)$, and this condition reduces to \eqref{angledomain}. The poles $p^{\ell_r}=p$ of \eqref{holo} therefore lie on the boundary of the region of positive angle structures. For complex angles the pole condition $p^{\ell_r}=p$ includes the periodicity in the imaginary direction, and positivity is used only for real angles.}
\begin{proposition}\label{prop:holo}
For $\operatorname{Re}\ell_r<1$, $r=1,\dots,4$, the curve integral of the figure-eight knot is
\begin{equation}\label{holo}
Z_p^{\mathrm{curve}}(4_1;\mu,\lambda)=L_p(E,1)^{-1}-\frac4p+\cp\sum_{r=1}^4\frac{p^{\ell_r}}{p-p^{\ell_r}} .
\end{equation}
\end{proposition}
\noindent The poles $p^{\ell_r}=p$ of \eqref{holo} lie in the directions of the strict boundary slopes $\pm4$ of the figure-eight knot, see Appendix~\ref{app:slopes41}.

\subsection{Local constancy of the fiber integral}\label{sec:limit41}

We now show that for the two-tetrahedron triangulation of $4_1$ the character integral with the conductor cutoff is equal to the curve integral. In this case \eqref{fiber} contains one variable $g$, and the fibers are the curves
\begin{equation}
X_g:\quad uv=g\,(1-u)^2(1-v)^2 .
\end{equation}
The change of variables $x=g(u-1)$, $y=-g^2(u-1)^2(v-1)$ identifies $X_g$ with the elliptic curve
\begin{equation}\label{Eg}
E_g:\quad y^2+xy+gy=x^3+gx^2,\qquad \Delta(g)=g^4(1-16g),
\end{equation}
and the induced measure at equal angles is again the absolute value of the invariant differential $dx/(2y+x+g)$. For $g=1$ this is the curve \eqref{E41}.

Now let $g\in1+p^K\Z_p$. If $p\neq3,5$, then $\Delta(g)$ is a unit, so that $E_g$ has good reduction, and its reduction coincides with the reduction of $E$. If $p=3$ or $p=5$ and $K\ge2$, then $v_p(\Delta(g))=1$. In this case $E_g$ has multiplicative reduction of type $I_1$ with Tamagawa number one, and its reduction again coincides with the reduction of $E$. In both cases the model \eqref{Eg} is minimal, and Weil's formula \eqref{weils} gives
\begin{equation}
h(g)=\int_{E_g(\Q_p)}|\omega_{E_g}|_p=\int_{E(\Q_p)}|\omega_E|_p=h(1).
\end{equation}
The same is true for general angles. Indeed, the curves $E_g$ have the same four ideal points, and the functions $M$ and $H$ have the same orders and the same reductions, so that the computation of Section~\ref{sec:holo41} gives the same answer for all such $g$. Therefore $h$ is constant on the ball $1+p^K\Z_p$, and by \eqref{fiber}
\begin{equation}\label{chareqcurve}
Z^{\mathrm{char}}_{p,K}(4_1)=Z^{\mathrm{curve}}_p(4_1)\qquad\text{for }K\ge2 ,
\end{equation}
and for $K\ge1$ if $p\neq3,5$. This holds for all angles in the domain \eqref{angledomain}.

The result \eqref{chareqcurve} is in agreement with the stabilization of the conductor sum found in Section~\ref{sec:cond41}. It is a special case of \eqref{stab}, with the explicit value $K_0=2$. Note that the number $16$ in \eqref{sixgamma} is the same as in the discriminant \eqref{Eg}. For $p=3,5$ and $K=1$ the ball $1+p\Z_p$ contains the curves $E_g$ with $v_p(\Delta(g))\ge2$, which have different Tamagawa numbers. Averaging $h(g)$ over this ball, one finds
\begin{equation}\label{ZK1}
Z^{\mathrm{char}}_{p,1}=Z^{\mathrm{curve}}_p+\frac1p,\qquad p=3,5.
\end{equation}
The extra term $1/p$ is cancelled by the contribution $-1/p$ of the conductor level $f=2$.\footnote{For instance, for $p=3$ the curves with $g\equiv4$ modulo $9$ have non-split reduction of type $I_n$ with $n=v_3(1-16g)\ge2$, and the average of $h$ over $1+3\Z_3$ is $5/3$, in agreement with \eqref{ZK1}.}

For the sister manifold $m003$ the fibers are the same curves with $g$ replaced by $1/g$, and \eqref{chareqcurve} holds as well.

\subsection{A degenerate triangulation with three tetrahedra}\label{sec:limit3}

We now consider the triangulation of the figure-eight knot complement with three tetrahedra, which is obtained from the standard one by a $2$-$3$ move. Here we have two free edges, and the fibers in \eqref{fiber} depend on two parameters. In terms of $z_i=1-u_i$ the equations of the fibers can be written as
\begin{equation}\label{fiber3}
z_0z_1z_2=a,\qquad (1-z_1)(1-z_2)=g\,a\,\frac{(1-z_0)^2}{z_0^3},
\end{equation}
where $a^{-1}$ is the value of the gluing function of the new edge of valence three, and $g$ is the value of the second gluing function. The gluing curve corresponds to $a=g=1$. Eliminating $z_1$ and $z_2$, one obtains the curve
\begin{equation}\label{Cag}
C_{a,g}:\quad W^2=\big(z^3+az^2-ga(1-z)^2\big)^2-4az^5,\qquad z=z_0,\quad W=z_0^3(z_2-z_1).
\end{equation}
At the complete structure, the two tetrahedra on the original side of the move are regular. The new edge meets each of the three tetrahedra at angle $2\pi/3$, with the other two angles equal to $\pi/6$. In the $z_i$ coordinates, the density is $\rho_\alpha=\prod_i\abs{z_i}^{-5/6}\abs{1-z_i}^{-1/3}$. For unit $a,g$, the two fiber equations give $\rho_\alpha=\abs{z/(1-z)}$. Denote the left sides minus the right sides of \eqref{fiber3} by $F_1,F_2$. Clearing the gluing functions in the delta constraints gives the factor $\abs{(1-z)^2/z^3}$. Since $\partial(F_1,F_2)/\partial(z_1,z_2)=z(z_1-z_2)$, its absolute value is $\abs{W/z^2}$. The induced measure is therefore
\begin{equation}\label{omega3}
\Big|\frac{(z-1)\,dz}{W}\Big|_p ,
\end{equation}
so that the fiber integral $h(a,g)$ is the integral of \eqref{omega3} over $C_{a,g}(\Q_p)$.

For generic $(a,g)$ with $a\neq1$ the curve \eqref{Cag} has genus two, and \eqref{omega3} is given by a holomorphic differential with two simple zeros at the points $(z,W)=(1,\pm(1-a))$. For $a=1$ the right-hand side of \eqref{Cag} is equal to
\begin{equation}
(z-1)^2\big(z^4-2gz^3-2gz^2+g^2(z-1)^2\big),
\end{equation}
i.e.\ the curve has a node at $z=1$. For generic $g$ its normalization is an elliptic curve, and \eqref{omega3} becomes its invariant differential. For $g=1$ this elliptic curve is again the curve \eqref{E41}, in agreement with \eqref{inv23}. Note that at the node one has $z_0=1$, and by \eqref{fiber3} with $a=1$ also $z_1z_2=1$ and $(1-z_1)(1-z_2)=0$, i.e.\ $z_1=z_2=1$. Thus the node corresponds to $u_0=u_1=u_2=0$, i.e.\ all three tetrahedra are flat. Such points do not belong to the domain $\Omega$, and they are absent on the gluing curve. However, on the nearby fibers with $a\neq1$ the node is replaced by a small region of genuine points where all three tetrahedra are almost flat.

In Appendix~\ref{app:3tet} we compute the contribution of this region. For $p>3$, $g\in1+p^2\Z_p$ and $0<\abs{a-1}\le p^{-2}$ we find
\begin{equation}\label{hcont}
h(a,g)=h(1,g)-\abs{a-1}\left[\Big(\frac{-3}{p}\Big)\frac{p+1}{p}+\frac{2}{p+1}\right],
\end{equation}
where $\big(\tfrac{-3}{p}\big)$ is the Legendre symbol. Thus the fiber integral is continuous at $a=1$, but it is not locally constant. On the other hand, $h(1,g)$ is constant for $g\in1+p^2\Z_p$, as in Section~\ref{sec:limit41}. Averaging \eqref{hcont} over the ball $a,g\in1+p^K\Z_p$, we obtain for $K\ge2$
\begin{equation}\label{ZK3}
Z^{\mathrm{char}}_{p,K}=Z^{\mathrm{curve}}_p-p^{-K}\left[\Big(\frac{-3}{p}\Big)+\frac{2p}{(p+1)^2}\right],\qquad p>3 .
\end{equation}
For $p>3$ the correction in \eqref{ZK3} is nonzero for every $K\ge2$, and the regulated integral converges to the two-tetrahedron answer. At $p=3$ the node meets a branch point modulo $p$, so the local calculation changes. We evaluate \eqref{cutoffcurve} by counting residues modulo $3^K$ in boxes of depth at most $50$.\footnote{The gluing functions used in the residue count are $G_1=(z_0z_1z_2)^{-1}$ and $G_2=z_0^2(1-z_1)(1-z_2)/(z_1z_2(1-z_0)^2)$.}
\begin{equation}\label{ZK33}
Z^{\mathrm{char}}_{3,K}\approx 1.62500,\ 1.43056,\ 1.36574,\ 1.34414
\qquad\text{for } K=2,3,4,5.
\end{equation}
The numerical decrease towards $4/3$ is consistent with a correction of order $3^{-K}$.

This result agrees with the analysis of Appendix~\ref{sec:nondeg}. The gluing equations of the three-tetrahedron triangulation are degenerate, and the node is the trace of the degenerate configuration found there. Indeed, for $u_i=t_i$ with small $t_i$ the leading terms of the two equations \eqref{fiber3} at $a=g=1$ are $1=1$ and $t_1t_2=t_0^2$, so that all three tetrahedra are of type $0$ and the rank of the leading equations is equal to one. Therefore \eqref{stab} does not apply, in agreement with the failure of stabilization for $p>3$. For $p>3$ the difference comes only from the fibers which pass near the degenerate shapes, and it disappears in the limit $K\to\infty$. We expect that this mechanism works for other degenerate triangulations as well, at least for a suitable range of the angles.

\section{The sister manifold and the knot \texorpdfstring{$5_2$}{5\_2}}\label{sec:other}

In this section, we consider the sister manifold $m003$ and the knot $5_2$.

\subsection{The sister manifold \texorpdfstring{$m003$}{m003}}\label{sec:m003}

For the sister manifold $m003$, which is also triangulated by two regular ideal tetrahedra, the gluing equation is
\begin{equation}\label{Fm003}
u(1-u)\,v(1-v)=1 .
\end{equation}
Set $U=u/(u-1)$, $V=v/(v-1)$ and $D=(1-u)^2(1-v)^2$. The sister polynomial $UV(1-U)(1-V)-1$ pulls back to $F/D$, with $F$ as in \eqref{F41}. The equal-angle density on the sister curve is one. The factor $\abs{D}$ from its delta function cancels the Jacobian $\abs{D}^{-1}$ of the substitution, giving precisely $du\,dv\,\delta(F)$ as in Section~\ref{sec:41curve}. Hence
\begin{equation}\label{m003L}
Z_p^{\mathrm{curve}}(m003)=Z_p^{\mathrm{curve}}(4_1)=L_p(E,1)^{-1}
\end{equation}
at the complete structure for all odd $p$. Thus the gluing curve of the sister manifold is the same elliptic curve 15a8 with the same differential, and the two manifolds are distinguished only by their angle dependence.

For $m003$ the gluing curve, the measure at the complete structure and the four ideal points are the same as for $4_1$, and the formula \eqref{ellr} of Appendix~\ref{sec:holonomy} gives
\begin{equation}\label{holom003}
\{\ell_r\}=\{\pm(\tfrac32\mu_S-\lambda_S),\ \pm(\tfrac12\mu_S+\lambda_S)\}.
\end{equation}
Therefore the partition function of $m003$ is given by the right-hand side of \eqref{holo} with these linear forms. We have also compared it with the direct conductor sums at $p=5,7$, and the relative difference is about $10^{-10}$.

\subsection{The knot \texorpdfstring{$5_2$}{5\_2} and a curve of genus two}\label{sec:52}

For the knot $5_2$ we use the standard three-tetrahedron triangulation. Denoting the shape variables by $(u,s,w)$, one can write the gluing equations as
\begin{equation}\label{glue52}
usw-us+u-sw+s+w-1=0,\qquad usw-uw+s^2=0 .
\end{equation}
Eliminating $u=-s^2/(w(s-1))$, one obtains a quadratic equation for $w$,
\begin{equation}
(s-1)^2w^2+\big(s^3-(s-1)^2\big)w-s^2(s-1)=0 .
\end{equation}
Hence the gluing curve is birational to the hyperelliptic curve
\begin{equation}\label{C52}
C:\quad y^2=(s^3-s^2+1)(s^3+3s^2-4s+1),\qquad y=2(s-1)^2w+s^3-(s-1)^2,
\end{equation}
of genus two. The first factor defines the trace field of $5_2$, i.e.\ the cubic field of discriminant $-23$. The discriminant of the sextic in \eqref{C52} is $-2^{12}\cdot7^2\cdot23$, and the conductor of $C$ is $1127=7^2\cdot23$.\footnote{The conductor and the reduction types were computed with PARI/GP \cite{PARI}. The curve has good reduction at $p=2$.}

At the complete structure the induced measure takes the following form (see Appendix~\ref{app:52measure})
\begin{equation}\label{omega52}
\Big|\frac{s\,ds}{y}\Big|_p .
\end{equation}
The differential $s\,ds/y$ is holomorphic on $C$ and has two simple zeros, at the points $(s,y)=(0,\pm1)$. Let $p$ be an odd prime. The two zeros have distinct reductions, and the reduction of $s\,ds/y$ has no other zeros at the nonsingular points of the reduction of \eqref{C52}. The residue disc of an ordinary nonsingular point contributes $1/p$ to the integral of \eqref{omega52}, while a disc around a zero contributes
\begin{equation}
\int_{p\Z_p}\abs{t}\,dt=\frac1{p(p+1)} .
\end{equation}
For $p\neq7,23$ the curve \eqref{C52} has good reduction, and all points of the reduction are nonsingular. For the bad primes $p=7$ and $p=23$ the reduction has one singular point $(s_0,0)$, with $s_0=6$ and $s_0=16$, respectively, where the sextic $D(s)$ in \eqref{C52} has a triple and a double root, respectively. Indeed, modulo $7$ one has
\begin{equation}\label{D7}
D(s)\equiv(s+1)^3(s+3)(s^2+3s-2)\pmod 7 .
\end{equation}
Moreover,
\begin{equation}\label{Ds0}
D(6)\equiv42\pmod{49},\qquad D(16)\equiv230\pmod{529}.
\end{equation}
Since $D'(s_0)$ is divisible by $p$, one has
\begin{equation}\label{vpD}
v_p\big(D(s)\big)=1\qquad\text{for all }s\in s_0+p\Z_p .
\end{equation}
Hence $D(s)$ is not a square, and there are no points of $C(\Q_p)$ which reduce to the singular point. As a result, we obtain the following statement.
\begin{proposition}\label{prop:52}
For every odd prime $p$ the curve integral of the knot $5_2$ at the complete structure is
\begin{equation}\label{52}
Z_p^{\mathrm{curve}}(5_2)=\frac{\#C^{\mathrm{ns}}(\F_p)-2}{p}+\frac{2}{p(p+1)}=\frac{\#C^{\mathrm{ns}}(\F_p)}{p}-\frac{2}{p+1},
\end{equation}
where $\#C^{\mathrm{ns}}(\F_p)$ is the number of nonsingular points of the reduction of \eqref{C52}.
\end{proposition}
\noindent For $p\neq7,23$ this is the number of points $\#C(\F_p)$. The values for the first primes are given in Table~\ref{tab:52}, and they agree with the numerical evaluation of the curve integral. Because of the zeros of the differential, \eqref{52} is not a local $L$-factor. Since the gluing equations of this triangulation are nondegenerate, by \eqref{stab} the character integral with the conductor cutoff is equal to \eqref{52} for all sufficiently large $K$. The computations of Appendix~\ref{sec:nondeg} give agreement at the tested levels for $p=3,5$ and from $K=2$ at $p=7$. Note that Theorem~\ref{thm:stab} does not specify the first stable level $K_0$.

\begin{table}[htbp]\centering\small
\begin{tabular}{lrrrrrrrrrr}\toprule
$p$&3&5&7&11&13&17&19&23&29&31\\\midrule
$Z_p^{\mathrm{curve}}(5_2)$&$\frac32$&$\frac{16}{15}$&$\frac{37}{28}$&$\frac{91}{66}$&$\frac67$&$\frac89$&$\frac{151}{190}$&$\frac{277}{276}$&$\frac{436}{435}$&$\frac{449}{496}$\\[1mm]
$\#C^{\mathrm{ns}}(\F_p)$&6&7&11&17&13&17&17&25&31&30\\\bottomrule
\end{tabular}
\caption{Curve integrals for $5_2$ at the complete structure, and the number of nonsingular points of the reduction of \eqref{C52}.}\label{tab:52}
\end{table}

We now turn to the angle dependence. The six ideal points of $5_2$ are the points of the curve \eqref{C52} with $s=0,1,\infty$. For all odd $p$ they have distinct nonsingular reductions, and the peripheral functions are units outside their residue discs. Repeating the computation of Section~\ref{sec:holo41}, in the notation of Appendix~\ref{sec:holonomy} we obtain
\begin{equation}\label{holo52}
Z_p^{\mathrm{curve}}(5_2;\mu_S,\lambda_S)=\frac{\#C^{\mathrm{ns}}(\F_p)-6}{p}+\cp\sum_{r=1}^6\frac{p^{\ell_r}}{p^{1+k_r}-p^{\ell_r}},
\end{equation}
where
\begin{equation}
\{\ell_r\}=\{\pm(5\mu_S+\lambda_S/2),\ \pm\lambda_S/2,\ \pm(2\mu_S+\lambda_S/2)\},
\end{equation}
and $k_r=1$ for the first pair and $k_r=0$ for the other two. At $\mu_S=\lambda_S=0$ this formula reduces to \eqref{52}. We have checked \eqref{holo52} by a direct numerical integration over $C(\Q_p)$ at $p=3,7,11,13$. The series in \eqref{holo52} converge for $\ell_r<1+k_r$, and their poles lie in the directions of the slopes $10$, $0$ and $4$. Unlike the case of the figure-eight knot, all boundary slopes of $5_2$ appear. In Appendix~\ref{sec:slopecomp} we show that for $4_1$, $m003$ and $5_2$ the slopes obtained from the ideal points agree with the boundary slopes of spun-normal surfaces in these triangulations. For $6_1$ and $7_2$ the compatible rays of valuations give the boundary slopes as well, although some of these rays remain to be verified as branches of the gluing curve.

\section{Concluding remarks}\label{sec:concl}

In this work, we have studied the $p$-adic pentagon identity and the state integral on ideal triangulations built from it. The state variables are characters of $\Q_p^\times$ on the edges, and by the $p$-adic beta integral the state integral becomes an integral over the $\Q_p$-points of the gluing curve with an explicit measure. This is the $p$-adic case of the edge-type state integral of Garoufalidis and Kashaev \cite{Garoufalidis:2023dhd}. Our main results can be summarized as follows.

First, we proved the pentagon identity for arbitrary characters of $\Q_p^\times$ and wrote it as a star-triangle relation for integral operators. This leads to a $p$-adic Bailey lemma and to the transformation formula \eqref{transf} for an integral of eight gamma functions.

Second, we showed that the curve integral is invariant under the $2$-$3$ move, provided that no component of the gluing curve consists of flat tetrahedra. If, in addition, the gluing equations are nondegenerate at the degenerate shapes, the sum over conductors stabilizes and the character integral is equal to the curve integral. This is the case for the standard triangulations of $4_1$, $m003$ and $5_2$.

Third, for the figure-eight knot the measure on the gluing curve is the invariant differential of the elliptic curve 15a8, and at equal angles the partition function is the inverse local $L$-factor at every odd prime. For the sister manifold $m003$ the curve and the measure are the same, but the angle dependence is different. For the knot $5_2$ the gluing curve has genus two, and the measure is a holomorphic differential with two simple zeros at ideal points.

Fourth, in all three examples the angle dependence is a sum of geometric series attached to the $\Q_p$-rational ideal points of the gluing curve, and the poles of these series lie in the directions of the boundary slopes.

Let us mention some open problems. The first one is the relation between the character integral and the curve integral for degenerate gluing equations. In the nondegenerate case the two integrals coincide, see \eqref{stab}, and in general one only has the inequality \eqref{liminf}. For the three-tetrahedron triangulation of $4_1$ the gluing equations are degenerate, and for $p>3$ the character integral converges to the curve integral with an explicit correction of order $p^{-K}$, see \eqref{ZK3}. At $p=3$ the computed cutoffs are consistent with convergence to the curve integral. It would be interesting to find a general condition for the continuity of the fiber integral in \eqref{fiber}, which we expect to depend on the angle structure. The $2$-$3$ invariance \eqref{inv23} of the curve integral does not depend on this question, but it requires that no component of the gluing curve consists of points where the new tetrahedra are flat. It would be interesting to understand the contribution of such components for non-geometric triangulations.

The relation \eqref{GKweight} identifies our tetrahedral weight with the one of \cite{Garoufalidis:2023dhd}. Section~\ref{sec:holo41} matches the peripheral weights explicitly for the figure-eight knot. Extending this comparison to the gauge quotient and peripheral data for a general triangulation remains open.

The star-triangle relation and the pentagon identity both come from the $p$-adic beta integral, but the invariants built from them are of a different nature. The first ones are invariants of knot diagrams obtained from a spin model \cite{Gahramanov:2026qnx}, while the second ones are state integrals on ideal triangulations of the knot complement. It would be interesting to understand whether the two can be related, for example through the vertex form of the Yang-Baxter operator.

For the knot $5_2$ the partition function \eqref{52} is not a local $L$-factor, and it would be interesting to understand its relation to the $L$-function of the Jacobian of the curve \eqref{C52}. We also expect that the relation \eqref{slopegeneral} between the poles and the slopes can be used to detect boundary slopes of other knots.

The Bailey lemma of Section~\ref{sec:bailey} uses the star-triangle form \eqref{STRop} of the pentagon identity. In \cite{Gahramanov:2025qrs} a different form of the Bailey lemma was found for the tetrahedron index, where the kernel is a single tetrahedral weight. It would be interesting to construct its $p$-adic analogue with the weight \eqref{weight}, and to understand whether Bailey chains have a meaning for the state integrals, for instance as sequences of $2$-$3$ moves. Other Bailey pairs may also lead to new integral identities over $\Q_p$.

Finally, \eqref{allplaces} suggests an adelic interpretation. For the curve 15a8 one has $L(E,1)=0.35015\ldots$ and $\Omega_E/L(E,1)=16$, in agreement with the Birch and Swinnerton-Dyer formula. Therefore one can formally write
\begin{equation}\label{adelic}
Z_\infty(4_1)\prod_pZ_p(4_1)=\frac{\Omega_E}{L(E,1)}=|E(\Q)_{\mathrm{tors}}|^2=16,
\end{equation}
where $E(\Q)_{\mathrm{tors}}$ consists of the four ideal points, and the factor at $p=2$ is the curve integral discussed in Section~\ref{sec:real41}. This product requires a regularization, since the Euler product of $L(E,s)$ does not converge absolutely at $s=1$. It would be interesting to understand this formula, as well as the behavior of the $p$-adic partition function under Dehn filling.

\acknowledgments

Firdevs Karaku\c{s} is grateful to Igor Volovich and Irina Aref'eva for their guidance and warm hospitality during her research visit to the Steklov Mathematical Institute, where part of this work was carried out and where she learned much of the background on $p$-adic mathematical physics used here. She is also grateful to Daniil Stepanenko for many useful discussions and for his hospitality. Some of the ideas presented here were discussed at the workshop ``Fields and Strings 2026'' at the Steklov Mathematical Institute (Moscow, December 2026), and the paper was finalized during our visit to this workshop. We thank all the organizers, especially Dmitri Bykov and Edvard Musaev. Parts of the computations, of the code and of the drafting of this paper were carried out with the assistance of AI systems, namely Claude (Anthropic) and ChatGPT (OpenAI). Anthropic provided access to its Claude models through the Claude Team plan for scientists program. The work of Ilmar Gahramanov is supported by the Istanbul Integrability and Stringy Topics Initiative (istringy.org).

\appendix

\section{Proof of the pentagon identity}\label{app:pentproof}

In this appendix, we prove the identity \eqref{betapent} directly, and hence \eqref{pentagon} for arbitrary characters. By \eqref{beta}, the three beta functions on the right-hand side of \eqref{betapent} can be written as Mellin transforms,
\begin{equation}\label{threeMellin}
\int_{\Q_p}\gamma(s)\,k_0(s)\,\frac{ds}{\abs{s}},\qquad
\int_{\Q_p}\gamma^{-1}(w)\,k_2(w)\,\frac{dw}{\abs{w}},\qquad
\int_{\Q_p}\gamma(s)\,k_4(s)\,\frac{ds}{\abs{s}},
\end{equation}
respectively, where
\begin{equation}
\begin{aligned}
k_0(s)&=(\beta\xi)(x)\,\alpha^{-1}(1-x)\,\abs{x}^{\dot c_0}\abs{1-x}^{\dot a_0},& s&=\frac{1-x}{x},\\
k_4(s)&=(\alpha\eta)(y)\,\beta^{-1}(1-y)\,\abs{y}^{\dot c_4}\abs{1-y}^{\dot a_4},& s&=\frac{1-y}{y},\\
k_2(w)&=(\xi\eta)(1-w)\,\abs{w}^{\dot a_2}\abs{1-w}^{\dot c_2-1}.
\end{aligned}
\end{equation}
For positive angles these functions are integrable with respect to the measure $ds/\abs{s}$ on $\Q_p^\times$. We assume in addition that
\begin{equation}\label{L2cond}
\dot c_2>\tfrac12,\qquad \dot a_4+\dot c_4<\tfrac12 .
\end{equation}
Then $k_2$ and $k_4$ are also square integrable. Hence the multiplicative convolution $K=k_0*k_4$ is integrable and square integrable, and its Mellin transform is the product of the first and the third expressions in \eqref{threeMellin}. Applying the Parseval formula on the group $\Q_p^\times$ to the functions $K$ and $k_2$, we find that the right-hand side of \eqref{betapent} is equal to the absolutely convergent integral
\begin{equation}\label{position}
\int_{\Q_p^2}k_0\Big(\frac{1-x}{x}\Big)\,k_4\Big(\frac{1-y}{y}\Big)\,k_2\Big(\frac{(1-x)(1-y)}{xy}\Big)\,
\frac{dx\,dy}{\abs{x}\abs{1-x}\abs{y}\abs{1-y}} .
\end{equation}
We change the variables in \eqref{position} as follows
\begin{equation}\label{xyprime}
x'=\frac{x+y-1}{y},\qquad y'=\frac{x+y-1}{x},\qquad 1-x'=\frac{1-x}{y},\qquad 1-y'=\frac{1-y}{x} .
\end{equation}
This change of variables is birational, with the inverse $x=x'/(x'+y'-x'y')$, $y=y'/(x'+y'-x'y')$, and its Jacobian is $(x+y-1)/(xy)^2$. This is the change of variables used in the proof of the angled pentagon identity in \cite{Garoufalidis:2023dhd}. Using the relations \eqref{GKangles}, one can easily check that the integrand of \eqref{position} takes the form
\begin{equation}
\Psi_1(\alpha,x')\,\xi(x')\;\Psi_3(\beta,y')\,\eta(y')\,\frac{dx'\,dy'}{\abs{x'}\abs{y'}} .
\end{equation}
By \eqref{MellinPsi} the integral is the left-hand side of \eqref{betapent}.

Finally, we remove the conditions \eqref{L2cond} by analytic continuation. The admissible exponents form a convex domain $D$, given by $\dot a_i>0$, $\dot c_i>0$, $\dot a_i+\dot c_i<1$ together with \eqref{GKangles}. For complex exponents with real parts in $D$ the left-hand side of \eqref{betapent} is analytic. On the right-hand side, the term with a given unit part $\omega$ of $\gamma$ is analytic, since the poles of the integrand do not reach the contour, and by \eqref{gamma} it decreases like $p^{-2f}$ uniformly on compact subsets. Hence the right-hand side is analytic as well. The conditions \eqref{L2cond} define a nonempty open subset of $D$, which contains for instance the point $\dot a_0=\dot c_0=1/4$, $\dot a_2=1/10$, $\dot a_4=\dot c_4=1/20$, and the identity extends to all of $D$. Therefore \eqref{betapent} and \eqref{pentagon} hold for arbitrary characters, including the ramified ones.

Let us also evaluate the tail of the sum over conductors in \eqref{pentagon}, which we used in the numerical checks. Let $m\ge1$ be an upper bound for the conductor exponents of the six parameters, and let $\omega$ have exact conductor exponent $f\ge2m$. Since $2(f-m)\ge f$, one has $(1+p^{f-m}z)(1+p^{f-m}z')\equiv1+p^{f-m}(z+z')$ modulo $p^f$, and therefore
\begin{equation}
\omega(1+p^{f-m}z)=e^{2\pi icz/p^m},
\end{equation}
where $c$ is a unit modulo $p^m$, since $\omega$ is primitive. We split the Gauss sums in \eqref{gamma} into the cosets $r(1+p^{f-m}z)$. By orthogonality in $z$, only the residue class $r\equiv-c$ modulo $p^m$ survives for $\omega$, and $r\equiv c$ for $\omega^{-1}$. The unitary parts of the parameters are constant on these residue classes. Hence the six Gauss sums differ from the ones for $\omega$ and $\omega^{-1}$ by the factor $(a_1a_2a_3)(-c)\,(b_1b_2b_3)(c)=(a_1a_2a_3)(-1)$, where we used the balancing condition. By \eqref{gauss} the remaining product of Gauss sums is $\omega(-1)p^{-3f}$, which cancels the sign $\pi(-1)$, and the powers $p^{fs}$ in \eqref{gamma} combine into $p^f$. As a result, we obtain
\begin{equation}\label{tail}
\sum_{\operatorname{cond}(\omega)=f}\int\frac{\log p\,dt}{2\pi}\,
\pi(-1)\prod_{i=1}^3\Gamma_p(a_i\pi)\Gamma_p(b_i\pi^{-1})
=(a_1a_2a_3)(-1)\,N_f\,p^{-2f}.
\end{equation}
Therefore, if the sum over characters is cut off at the conductor exponent $F\ge2m-1$, the omitted tail has absolute value $(p-1)p^{-F-2}$. With this tail, the numerical checks of \eqref{pentagon} at $p=3,5$ with parameters of conductor up to two, and of \eqref{betapent} at $p=5,7$ with characters of conductor up to one, agree to relative accuracy of about $10^{-14}$.

\section{Stabilization of the conductor sum}\label{sec:nondeg}

In this appendix, we prove Theorem~\ref{thm:stab} and discuss a degenerate example.

\subsection{Nondegenerate gluing equations}\label{app:nondeg1}

We first define the nondegeneracy condition for the gluing equations. To this end, we rewrite the functions \eqref{gluing}. For a positively oriented tetrahedron with the shape variable $u$, the formulas \eqref{betasign} and \eqref{weight} show that the characters of the edges of the pairs $P_1$, $P_2$, $P_3$ are evaluated at
\begin{equation}\label{shapes}
\zeta_1=\frac{1}{1-u},\qquad \zeta_2=u,\qquad \zeta_3=\frac{u-1}{u},
\end{equation}
respectively, where the signs in \eqref{gluing} are included. For a negatively oriented tetrahedron one takes the inverse quantities. These are the three shape parameters of an ideal tetrahedron, and $G_e$ is the product of the shape parameters of all tetrahedra at the edge $e$.

\begin{figure}[htbp]\centering
\begin{tikzpicture}[line width=0.6pt,>={Stealth}]
\def\R{0.42}
\foreach \x/\lab/\col in {0/0/red!25,2.2/1/green!25,10/\infty/orange!30}
  {\fill[\col] (\x,0) circle (\R); \draw (\x,0) circle (\R); \node at (\x,0) {$\lab$};}
\foreach \x in {4.3,5.5,7.9} {\fill[blue!8] (\x,0) circle (\R); \draw (\x,0) circle (\R);}
\node at (6.7,0) {$\cdots$};
\draw[decorate,decoration={brace,amplitude=5pt}] (3.85,0.55)--(8.35,0.55) node[midway,above=6pt,font=\small]{$p-2$ regular discs, $\abs{u}=\abs{1-u}=1$};
\node[font=\small,align=center] at (0,-1.15) {type $0$\\ $t=u$\\ $\abs{t}^{\alpha_1-1}dt$};
\node[font=\small,align=center] at (2.2,-1.15) {type $1$\\ $t=1-u$\\ $\abs{t}^{\alpha_2-1}dt$};
\node[font=\small,align=center] at (10,-1.15) {type $\infty$\\ $t=1/u$\\ $\abs{t}^{\alpha_3-1}dt$};
\node[font=\small,align=center] at (6.1,-1.15) {regular\\ $\abs{u}^{\alpha_1-1}\abs{1-u}^{\alpha_2-1}du=du$};
\end{tikzpicture}
\caption{The residue discs of $\mathbb P^1(\Q_p)$ for one shape variable $u$. The discs around $0$, $1$ and $\infty$ contain the degenerate tetrahedra of type $0$, $1$ and $\infty$, with the local parameter $t$ and the density shown below. In the remaining $p-2$ discs the tetrahedron is regular and the density is equal to one.}\label{fig:types}
\end{figure}
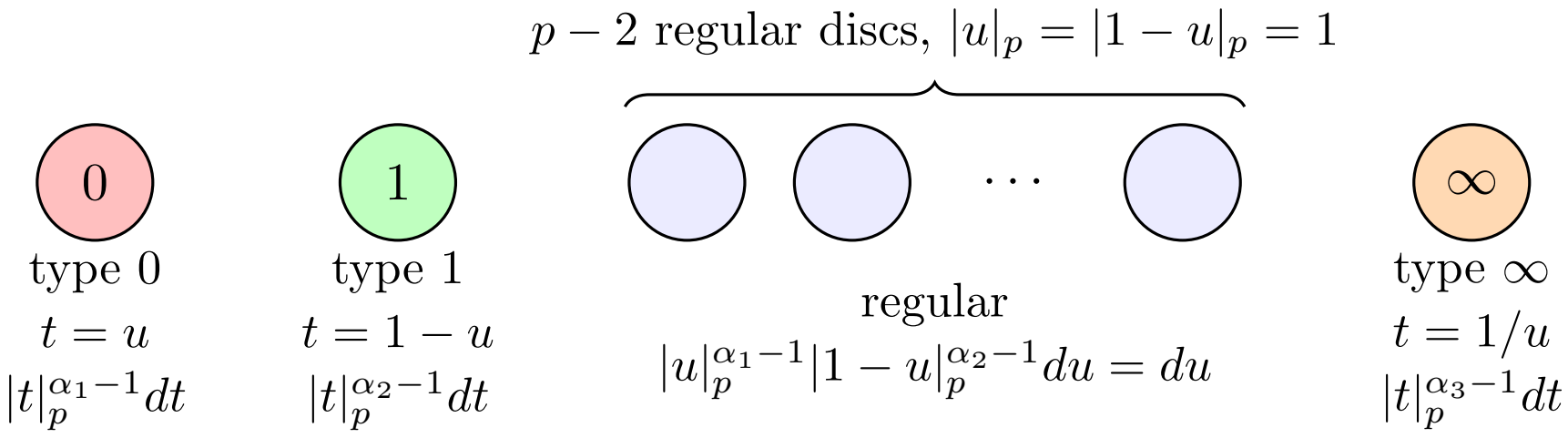

For $u\in\Q_p\setminus\{0,1\}$ exactly one of the cases $\abs{u}=\abs{1-u}=1$, $\abs{u}<1$, $\abs{1-u}<1$ and $\abs{u}>1$ takes place. In the first case we call the tetrahedron regular, and in the other three cases degenerate of type $0$, $1$ and $\infty$, respectively. For a degenerate tetrahedron we use the local parameter $t=u$, $t=1-u$ or $t=1/u$ and call $\nu=\operatorname{ord}_pt\ge1$ its depth. By \eqref{shapes} the shape parameters $(\zeta_1,\zeta_2,\zeta_3)$ of a degenerate tetrahedron are equal to
\begin{equation}\label{leading}
\Big(1,\ t,\ -\frac1t\Big),\qquad \Big(\frac1t,\ 1,\ -t\Big),\qquad \Big(-t,\ \frac1t,\ 1\Big)
\end{equation}
for the types $0$, $1$, $\infty$, up to factors which are integer powers of $1-t$. Moreover, in terms of $t$ the density of the tetrahedron takes the form
\begin{equation}\label{thetadens}
\abs{u}^{\alpha_1-1}\abs{1-u}^{\alpha_2-1}du=\abs{t}^{\theta-1}dt,\qquad \theta=\alpha_1,\ \alpha_2,\ \alpha_3,
\end{equation}
respectively, i.e.\ the exponent is the angle of the pair whose shape parameter tends to one (see Figure~\ref{fig:types}).

Let $\sigma$ be a choice of a set $S$ of tetrahedra together with a type for each of them. We denote by $G^\sigma_e$ the product of the shape parameters at the edge $e$, where the shape parameters of the tetrahedra of $S$ are replaced by their leading terms \eqref{leading}. Thus $G^\sigma_e$ is a monomial in the parameters $t_T$, $T\in S$, times a function of the remaining shape variables, and
\begin{equation}\label{Gsigma}
G_e=G_e^\sigma\,\prod_{T\in S}(1-t_T)^{k_{T,e}}
\end{equation}
with some integers $k_{T,e}$. We say that the gluing equations are nondegenerate if for every $\sigma$ the Jacobian matrix of the functions $G^\sigma_e$, $e\neq e_0$, with respect to the variables $t_T$, $T\in S$, and $u_T$, $T\notin S$, has rank $n-1$ at every point where
\begin{equation}\label{limitvar}
G^\sigma_e=1\quad\text{for all }e\neq e_0,\qquad 0<\abs{t_T}<1,\qquad u_T\neq0,1 .
\end{equation}
For the empty set $S$ this means that the gluing curve is smooth, while for the other $\sigma$ the equations \eqref{limitvar} describe the gluing equations near the degenerate shapes.

The proof of Theorem~\ref{thm:stab} consists of three steps.

\begin{itemize}
\item Let $X$ be a compact open subset of $\Q_p^n$, and let $F$ be an analytic map from $X$ to $\Q_p^{n-1}$ whose Jacobian matrix has rank $n-1$ at all points of $F^{-1}(1)$. By the $p$-adic inverse function theorem \cite{Igusa:2000}, a neighborhood of $F^{-1}(1)$ in $X$ is a finite disjoint union of polydiscs with the following property. On each polydisc one of the coordinates, say $x'$, can be chosen such that for every fixed $x'$ the map $F$ is a bijection of the polydisc in the remaining coordinates onto a coset of a lattice, and the absolute value of its Jacobian $J$ is constant. Outside these polydiscs $\abs{F-1}$ is bounded from below. Therefore for all sufficiently large $K$ one has
\begin{equation}\label{localstab}
p^{K(n-1)}\operatorname{vol}\big\{x\in X:\ F(x)\in1+p^K\Z_p^{\,n-1}\big\}=\int_{F^{-1}(1)}\frac{dx'}{\abs{J}} ,
\end{equation}
i.e.\ the left-hand side does not depend on $K$ and is equal to the induced measure of the curve $F^{-1}(1)$. The conditions of the inverse function theorem are stable under small perturbations. Hence the same polydiscs and the same $K$ serve for all maps with the components $F_e\,(1+p^L\epsilon_e)$, where $L$ is sufficiently large and $\epsilon_e$ are power series with integer coefficients.

\item We divide $\Omega$ into boxes. A box is given by the type and the depth of every degenerate tetrahedron, and we write $t_T=p^{\nu_T}\tau_T$ with $\abs{\tau_T}=1$. By \eqref{thetadens} the measure $\rho_\alpha\prod_Tdu_T$ on a box is the Haar measure in the unit variables $\tau_T$ and in the shapes $u_T$ of the regular tetrahedra, times the constant $p^{-\sum_T\theta_T\nu_T}$. There are infinitely many boxes, and the point is to group them into finitely many classes, such that in each class the cutoff integral is described by the same map, up to small corrections.

To this end, we fix integers $1=c_0\le c_1\le\dots\le c_n$, which will be chosen below. We assign depth zero to the regular tetrahedra and order the depths of a box as $d_1\le\cdots\le d_n$. Let $j$ be the least index in $\{0,\ldots,n-1\}$ with $d_{j+1}\ge c_{j+1}$, and $j=n$ if there is no such index. Then $d_i<c_i\le c_j$ for $i\le j$, and we call the corresponding $j$ tetrahedra shallow. The remaining $n-j$ tetrahedra have depths at least $c_{j+1}$, and we call them deep. Let $S$ be the set of the deep tetrahedra and $\sigma$ the choice of their types.

Now we fix $j$, $\sigma$ and the types and depths of the shallow tetrahedra. For given $c_1,\ldots,c_j$ there are finitely many such data. By \eqref{Gsigma}, on the corresponding boxes one has
\begin{equation}
G_e(u)=p^{\Lambda_e}\,\prod_{T\in S}\tau_T^{\,b_{T,e}}\;R_e(u)\,\big(1+p^{c_{j+1}}\epsilon_e\big),\qquad \Lambda_e=\sum_{T\in S}b_{T,e}\,\nu_T ,
\end{equation}
where $b_{T,e}$ are the exponents of $t_T$ in the monomial $G^\sigma_e$, the function $R_e$ depends only on the shapes of the shallow tetrahedra, and $\epsilon_e$ are restricted power series with integer coefficients. The shapes of the shallow tetrahedra vary over a compact subset of $(\Q_p\setminus\{0,1\})^j$, so that $\abs{R_e}$ is bounded from above and from below. On the other hand, $G_e\in1+p^K\Z_p$ implies $\abs{G_e}=1$. Hence only finitely many integer vectors $\Lambda=(\Lambda_e)_{e\neq e_0}$ contribute. For each of them we obtain the map
\begin{equation}
F_\Lambda=\Big(p^{\Lambda_e}\prod_{T\in S}\tau_T^{\,b_{T,e}}\,R_e\Big)_{e\neq e_0}
\end{equation}
on a fixed compact set of the variables $\tau_T$, $T\in S$, and of the shapes of the shallow tetrahedra. This map depends on the depths of the deep tetrahedra only through $\Lambda$. Thus all boxes with the above data are described by finitely many maps $F_\Lambda$, up to the factors $1+p^{c_{j+1}}\epsilon_e$.

The rank condition for $F_\Lambda$ follows from the nondegeneracy. Indeed, a point of $F_\Lambda^{-1}(1)$ together with any depths $\nu_T$ giving the vector $\Lambda$ defines, by $t_T=p^{\nu_T}\tau_T$, a solution of \eqref{limitvar}. Since $G^\sigma_e$ is a monomial in the variables $t_T$, the logarithmic derivatives of $F_\Lambda$ with respect to $\tau_T$ are equal to the logarithmic derivatives of $G^\sigma_e$ with respect to $t_T$, and the derivatives with respect to the shallow shapes coincide. Therefore the two Jacobian matrices have the same rank $n-1$, and the first step applies to each map $F_\Lambda$. It gives a cutoff $K_\Lambda$ and a perturbation exponent $L_\Lambda$.

Finally, the maps $F_\Lambda$ with a given $j$ depend only on $c_1,\ldots,c_j$. Hence we can choose the numbers $c_{j+1}$ successively for $j=0,1,\ldots,n-1$, such that $c_{j+1}$ is not smaller than all $L_\Lambda$ of the maps with this $j$. For $j=n$ there are no deep tetrahedra and only finitely many boxes. With this choice \eqref{localstab} holds on every box for $K\ge K_0$, where $K_0$ is the maximum of the finitely many cutoffs $K_\Lambda$.

\item Finally, by \eqref{cutoffcurve} the cutoff integral is the sum of the left-hand sides of \eqref{localstab} over all boxes, with the weights $p^{-\sum_T\theta_T\nu_T}$. For $K\ge K_0$ every term is equal to the integral of the induced measure over the part of the gluing curve in the box. All terms are non-negative, and by Tonelli's theorem their sum over all boxes is the curve integral \eqref{curve}. This gives \eqref{stab}.
\end{itemize}

Exhausting the full-rank locus by compact open neighborhoods and using positivity of the cutoff integrand gives
\begin{equation}\label{liminf}
\liminf_{K\to\infty}Z^{\mathrm{char}}_{p,K}(\mathcal T)\ \ge\ Z_p^{\mathrm{curve}}(\mathcal T),
\end{equation}
where the right-hand side is taken over the locus on which the gluing Jacobian has rank $n-1$. The argument on compact sets controls the contribution there. The treatment of arbitrarily deep boxes is what requires the additional rank conditions on the leading equations.

In the examples the rank condition is polynomial in logarithmic derivatives. Using Gr\"obner bases, we have checked that for the two-tetrahedron triangulations of $4_1$ and $m003$ the equations \eqref{limitvar} together with the vanishing of the minors have no solutions over $\overline{\mathbb Q}$, so that these gluing equations are nondegenerate for all $p$. For the triangulation of $5_2$ the same is true, except for two choices $\sigma$ with three degenerate tetrahedra, where the equations $G^\sigma_e=1$ reduce to $t_0t_1t_2=-1$ and $t_0t_1^2t_2=1$. These equations have no solutions with $\abs{t_T}<1$, so that the gluing equations of $5_2$ are nondegenerate. We have also computed the cutoff integral of $5_2$ directly from \eqref{cutoffcurve}, by counting the solutions modulo $p^K$ in all boxes of depth at most $40$. At the complete structure the numerical values agree to six decimal places with the following fractions
\begin{equation}
\begin{aligned}
Z^{\mathrm{char}}_{3,K}(5_2)&\approx\tfrac32&&(K=1,\dots,4),\\
Z^{\mathrm{char}}_{5,K}(5_2)&\approx\tfrac{16}{15}&&(K=1,2,3),\\
Z^{\mathrm{char}}_{7,K}(5_2)&\approx\tfrac{41}{28},\ \tfrac{37}{28},\ \tfrac{37}{28}&&(K=1,2,3),
\end{aligned}
\end{equation}
and the last value in each row coincides with \eqref{52}.

For the three-tetrahedron triangulation of $4_1$ the condition fails. If all three tetrahedra are of type $0$, the equations \eqref{limitvar} reduce to the single equation $t_1t_2=t_0^2$ in the labeling of Section~\ref{sec:limit3}, which has solutions with $\abs{t_T}<1$. For $p>3$ the cutoff integral does not stabilize, see \eqref{ZK3}. Thus the condition cannot be dropped in \eqref{stab}, and a $2$-$3$ move can destroy it. However, by Proposition~\ref{prop:inv23}, the curve integral is the same for all triangulations related by admissible $2$-$3$ moves.

\subsection{The three-tetrahedron triangulation of the figure-eight knot}\label{app:3tet}

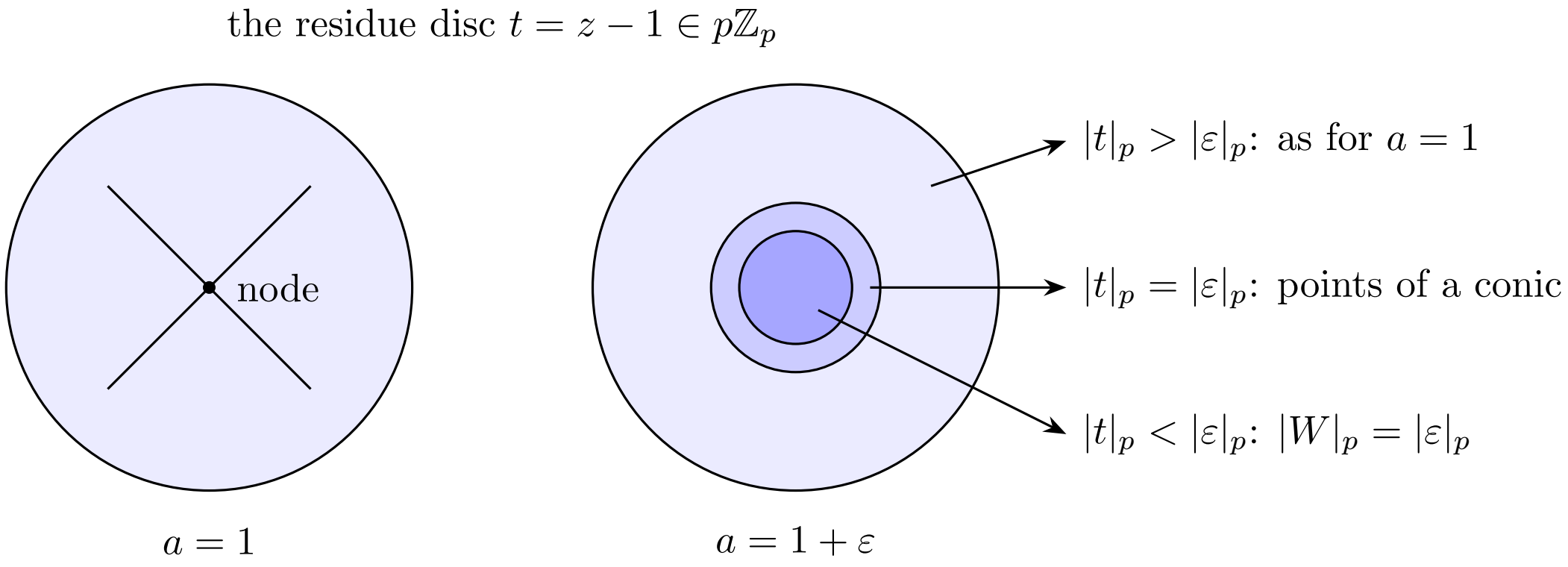
\begin{figure}[t]\centering
\begin{tikzpicture}[line width=0.6pt,>={Stealth}]
\begin{scope}
\fill[blue!8] (0,0) circle (1.8); \draw (0,0) circle (1.8);
\fill (0,0) circle (1.6pt); \node[right=3pt,font=\small] at (0,0) {node};
\draw (-0.9,-0.9)--(0.9,0.9) (-0.9,0.9)--(0.9,-0.9);
\node[font=\small] at (0,-2.25) {$a=1$};
\node[font=\small,align=center] at (2.6,2.3) {the residue disc $t=z-1\in p\Z_p$};
\end{scope}
\begin{scope}[xshift=5.2cm]
\fill[blue!8] (0,0) circle (1.8); \fill[blue!20] (0,0) circle (0.75); \fill[blue!35] (0,0) circle (0.5);
\draw (0,0) circle (1.8) (0,0) circle (0.75) (0,0) circle (0.5);
\node[font=\small] at (0,-2.25) {$a=1+\varepsilon$};
\draw[->] (1.2,0.9)--(2.4,1.3) node[right,font=\small]{$\abs{t}>\abs{\varepsilon}$: as for $a=1$};
\draw[->] (0.66,0)--(2.4,0) node[right,font=\small]{$\abs{t}=\abs{\varepsilon}$: points of a conic};
\draw[->] (0.2,-0.2)--(2.4,-1.3) node[right,font=\small]{$\abs{t}<\abs{\varepsilon}$: $\abs{W}=\abs{\varepsilon}$};
\end{scope}
\end{tikzpicture}
\caption{The residue disc of the node of $C_{1,g}$ (left) and the same disc on a nearby fiber $C_{a,g}$ with $a=1+\varepsilon$ (right). For $a\neq1$ the two branches through the node are replaced by the points in the inner discs, where all three tetrahedra are almost flat. These points give the correction \eqref{hcont} of order $\abs{\varepsilon}$.}\label{fig:node}
\end{figure}

Here we derive the formula \eqref{hcont} for the fiber integral of Section~\ref{sec:limit3}, i.e.\ we compute the contribution of the region near the node for $p>3$ and $g\in1+p^2\Z_p$. We put $t=z-1$ and $\varepsilon=a-1$, and assume that $0<\abs{\varepsilon}\le p^{-2}$. For $t\in p\Z_p$ one has
\begin{equation}\label{Wlocal}
W^2=\varepsilon^2-2\varepsilon\,t+(1-4g)\,t^2+\ldots,
\end{equation}
where the dots stand for the terms which are smaller in each of the regions considered below. Outside the disc $t\in p\Z_p$ the residue discs of the smooth points of the reduction, including the two discs at infinity, give the same integral for $C_{a,g}$ and $C_{1,g}$ by Hensel's lemma. For $p>3$ there is only one more singular point of the reduction, which appears at $p=5$. At $a=g=1$ the quartic factor has the double root $z\equiv-1$ modulo $5$. The value of the sextic at $z=-1$, $a=g=1$ is equal to $20$, so that the sextic has valuation one on this residue disc, and this remains true for $a,g\equiv1$ modulo $25$. Hence this disc contains no points of $C_{a,g}(\Q_p)$. Inside the disc $t\in p\Z_p$ there are three regions, which are shown in Figure~\ref{fig:node}.

\begin{itemize}
\item For $\abs{t}>\abs{\varepsilon}$ the right-hand side of \eqref{Wlocal} is $(1-4g)t^2$ times a principal unit. It is a square if and only if $-3$ is a square modulo $p$, and in this case the integrand of \eqref{omega3} is equal to one on both branches. This region contributes $\big(1+\big(\tfrac{-3}{p}\big)\big)\big(p^{-1}-\abs{\varepsilon}\big)$.
\item For $\abs{t}<\abs{\varepsilon}$ the right-hand side is $\varepsilon^2$ times a principal unit, so that $\abs{W}=\abs{\varepsilon}$ on both branches. This region contributes $2\abs{\varepsilon}/(p(p+1))$.
\item For $\abs{t}=\abs{\varepsilon}$ we put $t=\varepsilon s$ with a unit $s$. Then $W^2=\varepsilon^2(1-2s-3s^2)$ up to higher order terms, and the contribution is $\abs{\varepsilon}/p$ times the number of points of the conic $w^2=1-2s-3s^2$ over $\F_p$ with $s\neq0$, i.e.\ $\abs{\varepsilon}\big(p-2-\big(\tfrac{-3}{p}\big)\big)/p$.
\end{itemize}
For $\varepsilon=0$ only the first region is present, and it contributes $\big(1+\big(\tfrac{-3}{p}\big)\big)p^{-1}$. Taking the difference, we obtain \eqref{hcont}. We have checked \eqref{hcont} by a direct numerical integration over $C_{a,g}(\Q_p)$ at $p=5,7,11$. For instance, at $p=5$ the expression in the square brackets is equal to $-13/15$, and the numerical integration gives $h(a,1)-h(1,1)=0.8667\,\abs{a-1}$.

\section{Invariance of the curve integral under the \texorpdfstring{$2$-$3$}{2-3} move}\label{sec:23curve}

In this appendix, we prove Proposition~\ref{prop:inv23} by a change of the shape variables, using the shape parameters \eqref{shapes} of Appendix~\ref{sec:nondeg}.

Consider the five tetrahedra of Section~\ref{sec:tet}, which are all positively oriented. We denote by $u_0$, $u_1$, $u_2$ the shape variables of $[0123]$, $[0134]$, $[1234]$, and by $v_0$, $v_1$ the shape variables of $[0124]$, $[0234]$. By \eqref{shapes} the function of the edge $13$ is
\begin{equation}\label{G13}
G_{13}=\frac{u_0\,u_2\,(u_1-1)}{u_1} .
\end{equation}
On the surface $G_{13}=1$ in the space of the variables $u_0,u_1,u_2$ we put
\begin{equation}\label{uv}
v_0=u_0+u_1-u_0u_1,\qquad v_1=\frac{u_1(u_0-1)}{u_0},
\end{equation}
so that
\begin{equation}
1-v_0=(1-u_0)(1-u_1),\qquad 1-v_1=\frac{v_0}{u_0} .
\end{equation}
One can easily check that at each of the nine boundary edges of the bipyramid the product of the shape parameters of the three tetrahedra is equal to the product of the shape parameters of the two tetrahedra. The inverse of \eqref{uv} is given by
\begin{equation}\label{uvinv}
u_0=\frac{v_0}{1-v_1},\qquad u_1=\frac{v_0v_1}{v_0+v_1-1},\qquad u_2=\frac{v_1}{1-v_0} .
\end{equation}
Hence \eqref{uv} is a one-to-one map of the surface $G_{13}=1$ with $u_i\neq0,1$ onto the set of the points $(v_0,v_1)$ with $v_i\neq0,1$ and $v_0+v_1\neq1$.

Now we compare the measures. On the surface $G_{13}=1$ one has $u_2=u_1/(u_0(u_1-1))$ and $1-u_2=v_0/(u_0(1-u_1))$. The derivative of \eqref{G13} with respect to $u_2$ is $u_0(u_1-1)/u_1$, and the Jacobian of \eqref{uv} is
\begin{equation}
\frac{\partial(v_0,v_1)}{\partial(u_0,u_1)}=\frac{(u_0-1)\,v_0}{u_0^2} .
\end{equation}
With the angles $(a_i,b_i,c_i)$ of the three tetrahedra, the integration over $u_2$ gives the measure
\begin{equation}\label{measure3}
\abs{u_0}^{a_0+c_2-1}\abs{1-u_0}^{b_0-1}\abs{u_1}^{a_1+a_2-1}\abs{1-u_1}^{b_1+c_2-1}\abs{v_0}^{b_2-1}\,du_0\,du_1
\end{equation}
on this surface. On the other hand, with the angles of $[0124]$ and $[0234]$ given in Section~\ref{sec:tet}, the measure $\abs{v_0}^{a_0+a_1-1}\abs{1-v_0}^{b_1+c_2-1}\abs{v_1}^{a_1+a_2-1}\abs{1-v_1}^{b_1+c_0-1}dv_0\,dv_1$ takes the form
\begin{equation}
\abs{u_0}^{-a_1-a_2-b_1-c_0}\abs{1-u_0}^{a_1+a_2+b_1+c_2-1}\abs{u_1}^{a_1+a_2-1}\abs{1-u_1}^{b_1+c_2-1}\abs{v_0}^{a_0+a_1+b_1+c_0-1}\,du_0\,du_1 .
\end{equation}
By the balancing condition $b_0+c_1+b_2=2$ this expression coincides with \eqref{measure3}. Thus we obtain the following identity of measures
\begin{equation}\label{23curve}
\rho(u_0,u_1,u_2)\,\delta(G_{13}-1)\,du_0\,du_1\,du_2=\rho(v_0,v_1)\,dv_0\,dv_1 ,
\end{equation}
where $\rho$ stands for the density of the three and of the two tetrahedra, respectively. This is the $2$-$3$ move \eqref{23move} in terms of the shape variables, and it is closely related to the change of variables \eqref{xyprime}.

Now let $\mathcal T'$ be obtained from $\mathcal T$ by the $2$-$3$ move. By the covariance of the weight under the permutations of the vertices, it is enough to consider the labeling used above. The shape variables of the other tetrahedra and the edge $e_0$ are not changed. Then \eqref{uv} maps the gluing curve of $\mathcal T'$ one-to-one onto the gluing curve of $\mathcal T$ without the points with $v_0+v_1=1$, and by \eqref{23curve} it maps the measure of \eqref{curve} for $\mathcal T'$ to the one for $\mathcal T$. Both measures are positive, and finitely many points do not contribute. As a result, we obtain \eqref{inv23}, provided that no one-dimensional component of the gluing curve of $\mathcal T$ lies in the hypersurface $v_0+v_1=1$. By \eqref{uvinv}, on this hypersurface one has $u_0=u_2=1$ and $u_1=\infty$, i.e.\ the three new tetrahedra are flat. This proves Proposition~\ref{prop:inv23}.

The condition fails, for instance, when an edge of the common face has valence two in $\mathcal T$, but then $\mathcal T'$ admits no balanced angle structure. For the two-tetrahedron triangulations of $4_1$ and $m003$ the gluing curve is an irreducible curve of genus one, while $v_0+v_1=1$ is a rational curve, so that the condition is satisfied. In particular, the curve integral of the three-tetrahedron triangulation of $4_1$ is equal to the one of the standard triangulation.\footnote{We have also checked \eqref{inv23} numerically, by evaluating \eqref{curve} for the standard triangulations and for the ones obtained from them by $2$-$3$ moves, with the angles of the complete structure. For each value of one shape variable we solve the remaining gluing equations in $\Q_p$ by Hensel lifting, divide the density by the Jacobian minor and integrate over $p$-adic balls adaptively. For $4_1$ the triangulations with two, three and four tetrahedra give the same values at $p=3,5,7,11$ within the truncation error, which is about $10^{-3}$ at $p=3$ and $10^{-6}$ at $p=11$. For the knot $5_2$, which is considered in Section~\ref{sec:other}, the same is true for the triangulations with three and four tetrahedra at $p=5,7$.}

\section{Ideal points and boundary slopes}\label{app:slopes}

In this appendix, we relate the poles of the angle dependence to the boundary slopes, first for the figure-eight knot and then for a general triangulation.

\subsection{The figure-eight knot}\label{app:slopes41}

In the variables $w_1=u/(u-1)$, $w_2=v/(v-1)$ the gluing equation takes the familiar form $w_1(1-w_1)w_2(1-w_2)=1$ \cite{Sengun:2014}, and we take
\begin{equation}\label{peripheral}
q=w_2(1-w_1)=-M^{-1},\qquad \varrho=w_1(1-w_1)=-M/H .
\end{equation}
Here $q$ is the square of the meridian eigenvalue $m$, and $\varrho$ is the longitude eigenvalue $l$ up to a sign. In these terms \eqref{weighted} reads
\begin{equation}
d\nu_{\xi,\eta}=|\omega_E|_p\,\abs{q}^{-\xi-\eta}\abs{\varrho}^{-\eta},
\end{equation}
and \eqref{orders} gives $(\operatorname{ord}q,\operatorname{ord}\varrho)=(-1,2),(1,-2),(1,2),(-1,-2)$ at the four ideal points. The peripheral class $m^Pl^Q$ has vanishing order at an ideal point when
\begin{equation}\label{slope}
\frac P2\operatorname{ord}(q)+Q\operatorname{ord}(\varrho)=0,
\end{equation}
which gives the slopes $P/Q=\pm4$, each twice. The factor $1/2$ coming from the squared meridian is essential here. These are the strict boundary slopes of the figure-eight knot. Its complete set of boundary slopes is $\{-4,0,4\}$, the slope $0$ being that of the fiber \cite{HatcherThurston:1985} (see also \cite{BodenCurtis:2006}). Therefore the poles of the partition function do not detect all boundary slopes.\footnote{An ideal point of the deformation variety gives an essential surface only under additional hypotheses \cite{Tillmann:2005}.}

\subsection{A general triangulation}\label{sec:holonomy}

Now we consider a general triangulation $\mathcal T$ and generalize the computation of Section~\ref{sec:holo41}. We use the shape parameters $z_T=1-u_T$.\footnote{Here we assume that all tetrahedra are positively oriented, which is the case in all our examples.} For a peripheral curve $\gamma$ we consider the function
\begin{equation}\label{Hgamma}
H(\gamma)=\prod_Tz_T^{A_T}(1-z_T)^{B_T}
\end{equation}
on the gluing curve, where $A_T$, $B_T$ are the coefficients of the cusp equation of $\gamma$, i.e.\ the square of the eigenvalue of $\gamma$. Its angular holonomy is $\theta(\gamma)=\sum_T(A_T\alpha_{T,1}-B_T\alpha_{T,2})$, measured from its value at the complete structure, and we put $\mu_S=\theta(m)$, $\lambda_S=\theta(l)$ for the meridian $m$ and the longitude $l$.
\begin{proposition}\label{prop:NZ}
Let $\alpha$ be a balanced angle structure and let $\alpha^{(0)}$ be the angle structure of the complete hyperbolic structure. Then on the gluing curve one has
\begin{equation}\label{NZ}
\frac{\rho_\alpha}{\rho_{\alpha^{(0)}}}=\abs{H(m)}^{-\lambda_S/2}\,\abs{H(l)}^{\mu_S/2} .
\end{equation}
\end{proposition}
\noindent In particular, the partition function depends on the angles only through $(\mu_S,\lambda_S)$, cf.\ \cite{Wong:2026}.

\noindent\textit{Proof.} We associate to an edge or a cusp equation $\prod_Tz_T^{A_T}(1-z_T)^{B_T}=\pm1$ the vector $(A,B)\in\Z^{2n}$, and consider the symplectic form
\begin{equation}\label{omegaform}
\omega\big((A,B),(A',B')\big)=\sum_T\big(A_TB'_T-B_TA'_T\big).
\end{equation}
According to Neumann and Zagier \cite{Neumann:1985yjj}, the vectors $E_e$ of the edge equations span a space of dimension $n-1$, they are orthogonal to each other and to the vectors of the peripheral curves, and the form \eqref{omegaform} of two peripheral curves is twice their intersection number.\footnote{The sign of $\omega(m,l)$ depends on the orientation conventions. We have checked \eqref{NZrel} for the triangulations used here, and for all one-cusped manifolds among the first $1500$ entries of the census of orientable cusped hyperbolic 3-manifolds.} In particular,
\begin{equation}\label{NZrel}
\omega(E_e,E_{e'})=0,\qquad \omega(E_e,m)=\omega(E_e,l)=0,\qquad \omega(m,l)=2 .
\end{equation}
Let $\delta=\alpha-\alpha^{(0)}$. The left-hand side of \eqref{NZ} is $\prod_T\abs{z_T}^{\delta_{T,2}}\abs{1-z_T}^{\delta_{T,1}}$, which corresponds to the vector $v=(\delta_{T,2},\delta_{T,1})_T$. Since $\alpha$ and $\alpha^{(0)}$ are balanced, one finds $\omega(E_e,v)=0$ for all edges. Hence $v=x\,m+y\,l+\sum_ec_eE_e$, and by \eqref{NZrel} one has $\mu_S=2y$ and $\lambda_S=-2x$. Finally, the edge equations hold on the gluing curve, so that the terms with $E_e$ do not contribute, and we obtain \eqref{NZ}.

Next, let $r$ be a $\Q_p$-rational ideal point of the smooth projective model of a component of the gluing curve, with a local parameter $t$, and let the measure at the complete structure be $\abs{t}^{k_r}\abs{dt}$ times a unit near $r$. By \eqref{NZ}, for general angles the measure near $r$ is $\abs{t}^{k_r-\ell_r}\abs{dt}$ times a unit, where
\begin{equation}\label{ellr}
\ell_r=\tfrac12\big(\lambda_S\operatorname{ord}_rH(m)-\mu_S\operatorname{ord}_rH(l)\big).
\end{equation}
Hence the residue disc of $r$ contributes a geometric series with the ratio $p^{\ell_r-k_r-1}$, which has a pole at $p^{\ell_r}=p^{k_r+1}$. On the other hand, the eigenvalue of the peripheral class $m^Pl^Q$ has vanishing order at $r$ when $P\operatorname{ord}_rH(m)+Q\operatorname{ord}_rH(l)=0$. Writing $\ell_r=a_r\mu_S+b_r\lambda_S$, we obtain
\begin{equation}\label{slopegeneral}
\frac{a_r}{b_r}=-\frac{\operatorname{ord}_rH(l)}{\operatorname{ord}_rH(m)}=\frac PQ .
\end{equation}
We can summarize this result as follows.
\begin{proposition}\label{prop:slope}
Let $r$ be a $\Q_p$-rational ideal point of the gluing curve. Then a sufficiently small punctured disc around $r$ contributes to the curve integral a geometric series with the ratio $p^{\ell_r-k_r-1}$, where $\ell_r$ is the linear form \eqref{ellr} of the angular holonomies. If the vector $(\operatorname{ord}_rH(m),\operatorname{ord}_rH(l))$ is nonzero, the pole of this contribution lies in the direction of the peripheral slope \eqref{slopegeneral}.
\end{proposition}
For the figure-eight knot \eqref{ellr} gives again the four linear forms $\pm(2\mu_S\pm\lambda_S/2)$ of Section~\ref{sec:holo41}.

\subsection{Boundary slopes of more knots}\label{sec:slopecomp}

The orders of the peripheral functions at the ideal points for $4_1$, $m003$ and $5_2$ are collected in Table~\ref{tab:orders}.

\begin{table}[htbp]\centering\small
\begin{tabular}{llrrrr}\toprule
manifold&ideal points&$\operatorname{ord}_rH(m)$&$\operatorname{ord}_rH(l)$&$k_r$&slope\\\midrule
$4_1$&two points&$\pm1$&$\pm4$&0&$-4$\\
&two points&$\pm1$&$\mp4$&0&$4$\\\midrule
$m003$&two points&$\pm2$&$\mp1$&0&$1/2$\\
&two points&$\pm2$&$\pm3$&0&$-3/2$\\\midrule
$5_2$&$s=0$&$\pm1$&$\mp10$&1&$10$\\
&$s=1$&$\pm1$&$0$&0&$0$\\
&$s=\infty$&$\pm1$&$\mp4$&0&$4$\\\bottomrule
\end{tabular}
\caption{Orders of the peripheral functions at the ideal points, in the standard peripheral basis. Each line stands for two ideal points with opposite orders.}\label{tab:orders}
\end{table}

We also apply \eqref{slopegeneral} to the knots $6_1$ and $7_2$, with their standard four-tetrahedron triangulations, without computing the partition function.\footnote{For these two knots the ideal points were found as the rays of valuations compatible with the gluing equations. Most of them, but not all, have been confirmed numerically as ideal points of the gluing curve.} For $6_1$ the orders $(\operatorname{ord}_rH(m),\operatorname{ord}_rH(l))$ are $\pm(1,4)$, $\pm(1,0)$ and $\pm(1,-8)$, and for $7_2$ they are $\pm(1,14)$, $\pm(1,6)$, $\pm(1,4)$ and $\pm(1,0)$.

In Table~\ref{tab:slopes} we compare the slopes \eqref{slopegeneral} with the boundary slopes of spun-normal surfaces. The two sets agree in all five cases, although for $6_1$ and $7_2$ some of the slopes come from candidate rays.

\begin{table}[htbp]\centering\small
\begin{tabular}{lll}\toprule
manifold&$a_r/b_r$ from ideal points or candidate rays&\shortstack{spun-normal boundary slopes\\in this triangulation}\\\midrule
$4_1$&$4,\ -4$ (each twice)&$4,\ -4$\\
$m003$&$1/2,\ -3/2$ (each twice)&$1/2,\ -3/2$\\
$5_2$&$0,\ 4,\ 10$ (each twice)&$0,\ 4,\ 10$\\
$6_1$&$-4,\ 0,\ 8$&$-4,\ 0,\ 8$\\
$7_2$&$-14,\ -6,\ -4,\ 0$&$-14,\ -6,\ -4,\ 0$\\\bottomrule
\end{tabular}
\caption{Peripheral slopes from the ideal points and boundary slopes of spun-normal surfaces. For $6_1$ and $7_2$ some of the slopes are candidates obtained from compatible rays of valuations.}\label{tab:slopes}
\end{table}

\section{Details of the examples}\label{app:details}

In this appendix, we collect two computations for the examples of Sections~\ref{sec:examples} and~\ref{sec:other}.

\subsection{Jacobi sums and the conductor sum for the figure-eight knot}\label{app:jacobi}

We derive the formula \eqref{sixgamma} and the vanishing of the conductor levels $f\ge3$.

We fix $f\ge2$ and put $q=p^f$. We extend $\omega$ by zero to the nonunits modulo $q$. Since $\omega$ and $\omega^2$ are primitive modulo $q$, the Gauss-Jacobi relation and the reflection formula give
\begin{equation}
g(\omega)^2=q^{-1}J_f(\omega)\,g(\omega^2),\qquad g(\omega^2)g(\omega^{-2})=q^{-1},\qquad
J_f(\omega)=\sum_{a\bmod q}\omega(a)\omega(1-a).
\end{equation}
The Jacobi sum can be evaluated in closed form. Summing first over the shifts $a\to a+p^{f-1}b$, only the residue class $a\equiv1/2\pmod p$ survives, and writing $a=1/2+t$ one obtains
\begin{equation}
J_f(\omega)=\omega(1/4)\sum_{t\in p\Z_p/p^f\Z_p}\omega(1-4t^2).
\end{equation}
On the principal units one has
\[
\omega(1+z)=\psi\big(\kappa\log(1+z)/p^f\big),\qquad \kappa\in\Z_p^\times .
\]
The substitution $s=t\sqrt{\log(1-4t^2)/(-4t^2)}$, with the square root congruent to one modulo $p$, is a bijection of $p\Z_p/p^f\Z_p$, and the last sum becomes $p\,G_{f-2}(-4\kappa)$, where $G_m(b)=\sum_{r\bmod p^m}e^{2\pi ibr^2/p^m}$ is the quadratic Gauss sum and $G_0=1$. Using $G_m(b)^2=\big(\frac{-1}{p}\big)^mp^m$ for units $b$ we obtain
\begin{equation}\label{gausscancel}
J_f(\omega)^2=\Big(\frac{-1}{p}\Big)^f p^f\,\omega(16)^{-1},\qquad
p^{2f}g(\omega)^4g(\omega^{-2})^2=\Big(\frac{-1}{p}\Big)^f p^{-f}\,\omega(16)^{-1}.
\end{equation}
The second expression is exactly the product of the six gamma functions in \eqref{fig8} for $x=\omega\abs{\cdot}^{it}$. Indeed, the unramified part cancels, since the exponents of $x$ add up to zero and the angles add up to two. Finally, for a unit $z$ and $f\ge2$, character orthogonality gives
\begin{equation}
\sum_{\operatorname{cond}(\omega)=f}\omega(z)
=\varphi(p^f)\,\mathbf 1_{z\equiv1\,(p^f)}-\varphi(p^{f-1})\,\mathbf 1_{z\equiv1\,(p^{f-1})}.
\end{equation}
Since $v_p(16-1)\le1$ for odd $p$, the sum of $\omega(16)^{-1}$ over the characters of conductor exponent $f$ vanishes for $f\ge3$. For $f=2$ it is different from zero only if $16\equiv1$ modulo $p$, i.e.\ for $p=3,5$, and in this case the level $f=2$ contributes $-1/p$ to \eqref{fig8}.

\subsection{The measure for the knot \texorpdfstring{$5_2$}{5\_2}}\label{app:52measure}

Here we derive the measure \eqref{omega52}. We write the gluing equations \eqref{glue52} in the following form
\[
 F=uw-(1-u)(1-s)(1-w)=0,\qquad B=s^2-uw(1-s)=0 .
\]
In the multiplicative form \eqref{gluing} the two equations state that the two terms of $F$ and of $B$ are equal. Therefore clearing the denominators in the two delta functions multiplies the density on the curve by $\abs{uws^2}=\abs{s}\,\abs{usw}$. At the complete structure the first two angles of the three tetrahedra are $(a,b)$, $(b,b/2)$ and $(a,b)$, with $2a+3b=2$. These values follow from the arguments of $1-u_T$ and $1/u_T$ at the geometric solution, where $s^3-s^2+1=0$, $u=w=1/(1-s)$ and $s^2(1-s)=1$. Consequently
\[
 \rho_\alpha |usw|_p
 =|uw|_p^{a+b-1}|s|_p^b|1-s|_p^{-b/2}=1,
\]
where we used $(1-u)(1-w)=uw/(1-s)$ and $uw=s^2/(1-s)$. Finally, substituting $u=s^2/[w(1-s)]$ in $F$, one obtains the quadratic equation for $w$ of Section~\ref{sec:52} divided by $w(1-s)$. Since $B_u=-w(1-s)$ and the derivative of the quadratic polynomial with respect to $w$ is equal to $y$, the absolute value of the Jacobian $\partial(F,B)/\partial(u,w)$ is equal to $\abs{y}$ on the curve. This gives \eqref{omega52}.

\bibliographystyle{utphys}
\bibliography{padic_state_integral}
\end{document}